**AUTHOR’S VERSION**

August 2026

# Restoring price signals in electricity markets: A rule-based alternative to cost-plus regulation

**Erkan Erdogdu**

Energy Market Regulatory Authority, EPDK, Ankara, Turkiye

# Abstract

Electricity tariff setting in emerging economies often faces a governance trilemma between cost recovery, macroeconomic stability, and political acceptability. This paper develops and evaluates a transparent, rule-based tariff mechanism as an alternative to discretionary, audit-centered regulation. Using Turkiye as a case study for high-inflation and high-loss environments, we apply an Autoregressive Distributed Lag (ARDL) framework to examine whether residential electricity bills can be benchmarked against publicly observable cost drivers, specifically consumer price index (CPI) and wholesale market clearing prices (MCP). The empirical results indicate that the exchange rate does not enter the long-run tariff equation independently once wholesale market prices are included. Correlation and VIF diagnostics suggest that this reflects substantial collinearity among USD/TRY, CPI, and MCP, consistent with the interpretation that exchange-rate pass-through is largely embedded in wholesale market prices and broader inflationary dynamics. Residual diagnostics point to serial correlation, heteroskedasticity, and non-normality, especially after 2020. These patterns are consistent with delayed tariff adjustment and discretionary price smoothing. Building on the estimated relationship, the paper derives an illustrative rule-based benchmark that anchors regulated tariffs to observable macroeconomic and market variables and separates non-technical losses from standard tariff recovery. The proposed framework offers a replicable approach to tariff-rule design, showing how transparent indexation can improve policy discipline, reduce information asymmetry, and make subsidy choices more explicit in volatile electricity markets.

# Publication details

E-mail addresses: erkan@erdogdu.net, eerdogdu@epdk.gov.tr | ORCID: 0000-0001-6788-1090

# 1 Introduction

Electricity tariff setting has become a first-order governance problem in many power systems because it concentrates, in a single policy instrument, the tensions among cost recovery, macroeconomic stability, investment incentives, and distributional objectives. When inflation is high and wholesale electricity costs are volatile, delays or discretion in tariff updates can quickly translate into implicit subsidies, arrears, and abrupt “catch-up” adjustments that are socially contentious and economically distortive. In such environments, tariff policy also shapes the credibility of sector regulation and the quality of price signals that underpin efficiency and long-run adequacy. Where these signals are persistently suppressed or smoothed through discretionary interventions, the resulting wedge between economic cost and administered price can magnify fiscal burdens, weaken incentives for loss reduction, and deter investment, even when formal reforms have adopted the language of liberalization and incentive regulation.

This paper focuses on the design and empirical assessment of a transparent, rule-based tariff-setting mechanism intended to replace discretionary, audit-centered tariff determination with automated, data-driven adjustment. The mechanism is conceptually general: it is framed as a method of “regulation by rule” for network industries characterized by natural monopoly features and information asymmetry, rather than as a country-specific tariff proposal. Turkiye is used as a demanding case study for institutional illustration and empirical assessment because it combines precisely the conditions under which discretionary cost-plus regulation is most likely to fail: persistent inflationary pressure, sharp movements in wholesale prices, contested regulatory credibility, and salient non-technical losses. In this setting, the empirical task is to test whether a parsimonious rule anchored to publicly observable macroeconomic and market variables can approximate, in a statistically disciplined manner, the tariff path that a cost-reflective and institutionally credible regime would generate. This framing aligns with the broader insight that the success of incentive regulation depends less on adopting a label than on committing to enforceable rules that limit scope for political and bureaucratic discretion (Joskow, 2008; Littlechild, 1983), a point reinforced by recent evidence showing that regulatory constraints and rule design critically shape the distribution of gains between consumers and suppliers under dynamic pricing regimes (Guo and Weeks, 2022).

The specific empirical focus is the long-run and short-run relationship between regulated residential tariff outcomes and fundamental cost drivers, with particular attention to inflation (proxied by CPI) and wholesale market conditions (proxied by the day-ahead market clearing price, MCP). What is well understood in the literature is that cost-plus (rate-of-return) approaches tend to dull efficiency incentives and amplify information asymmetry, while high-powered incentive schemes—such as price caps—can strengthen incentives but require credible commitment and transparent parameterization (Jamison, 2014; Laffont and Tirole, 1986). It is also well documented that political economy constraints become more binding once sector investments are sunk, creating incentives for governments to suppress prices below long-run cost, especially under distributional pressure—a dynamic consistent with Vernon’s (1971) “obsolescing bargain.” What remains less developed, however, is an operational methodology that translates these conceptual insights into an implementable tariff rule that is (i) anchored to publicly observable variables, (ii) compatible with cost pass-through under inflation and wholesale price shocks, (iii) resilient to institutional weaknesses that undermine audit-based regulation, and (iv) explicit about how non-technical losses should be treated to avoid regressive cross-subsidization and perverse incentives (Jamil and Ahmad, 2019; Tasdoven et al., 2012).

The necessity of the research follows from the repeated institutional pattern observed in many emerging and developing economies: discretionary tariff reviews, even when motivated by prudence or “price smoothing,” often devolve into politically constrained price suppression, followed by episodic corrections that are disruptive to households and destabilizing for sector finance. In the Turkish context, concerns regarding regulatory governance and independence have been raised in the literature (Durakoğlu, 2011), while broader cross-country evidence highlights how weak political commitment and incomplete reforms can impede the realization of efficiency gains from liberalization (Erdogdu, 2007, 2014, 2025). At the same time, non-technical losses are not merely a technical nuisance; they are an enforcement and governance failure that interacts with tariff levels and affordability, potentially generating a self-reinforcing cycle of higher prices and higher theft (Jamil and Ahmad, 2019). These realities narrow the feasible design space for tariff reform: if a methodology depends on proprietary cost audits, discretionary parameter updates, or opaque reconciliation accounts, it remains vulnerable to the same institutional frictions that produced the problem. Conversely, committing ex ante to a transparent index-based rule can improve credibility and transparency and can make the fiscal cost of subsidies and policy choices more visible (Coady et al., 2006; Kojima, 2016).

Against this backdrop, the paper addresses a clear gap: the literature provides either (a) theoretical treatments of incentive regulation and principal–agent problems, or (b) empirical time-series analyses of prices and macro drivers, but seldom an integrated, replicable tariff-setting mechanism that uses econometric evidence to inform an explicit regulatory rule under high-inflation, high-volatility conditions. The central research question is therefore: can a parsimonious rule-based tariff formula, derived from ARDL-based long-run estimation using publicly observable CPI and wholesale price information, provide a transparent and institutionally disciplined benchmark for discretionary cost-plus regulation? Two operational sub-questions follow. First, to what extent do CPI and wholesale market prices jointly explain the long-run evolution of the regulated residential tariff (and the implied bill for a representative household) once the tariff is normalized to fixed consumption quantities? Second, does the estimated adjustment process imply a credible and predictable speed of convergence to fundamentals that could reduce the accumulation of deferred corrections commonly observed under discretionary regimes?

The study’s theoretical contribution is to formalize “regulation by rule” as an empirically disciplined alternative to “regulation by audit” in environments where auditability and commitment are systematically limited. Methodologically, the paper adopts the ARDL bounds-testing framework (Pesaran et al., 2001), which is well suited to macro-financial and energy applications because it can accommodate mixed integration orders while separating short-run dynamics from long-run equilibrium relationships. Substantively, the rule-based design is motivated by the classic efficiency–stability trade-off in energy pricing: while stronger exposure to marginal costs improves allocative efficiency, excessive volatility can be politically and socially destabilizing (Borenstein, 2005; Joskow, 2008). The proposed approach aims to preserve cost-reflective pass-through through transparent indexing while allowing adjustment to occur through a predictable error-correction path rather than through discretionary smoothing. Practically, the approach provides a replicable template for policy evaluation and reform design: the key inputs are public macro/market series, the estimation code and data can be packaged for replication, and the resulting rule yields an explicit benchmark against which actual tariff paths can be assessed for deviations consistent with political intervention or extraordinary policy objectives.

The paper proceeds as follows. Section 2 reviews the core conceptual foundations that motivate rule-based tariff setting, with emphasis on incentive regulation, institutional constraints, non-technical losses, and automatic pricing logic. Section 3 describes the regulated tariff-setting architecture in Turkiye and identifies the specific channels through which discretion and opacity enter the current regime. Section 4 presents the data and empirical strategy and develops the admissibility restrictions required for a rule-based tariff formulation. Section 5 reports the estimation results and robustness checks and derives the implied rule-based tariff. Section 6 interprets the findings for regulatory governance and market design, contrasting the discretionary regime with the rule-based alternative and drawing implications for transparency, predictability, and distributional policy design. Section 7 concludes.

# 2 Literature review

The determination of electricity tariffs constitutes one of the most technically complex and politically sensitive problems in regulatory economics. Electricity supply combines natural monopoly characteristics, capital intensity, and essential service provision, rendering tariff design central to efficiency, equity, and financial sustainability. Over time, the literature has evolved from early theoretical analyses of monopoly pricing toward a broader framework encompassing incentive regulation, institutional constraints, political economy considerations, and empirical price determination. This section synthesizes four interrelated strands of research relevant to the proposed rule-based tariff framework: (i) the transition from cost-based to incentive regulation, (ii) regulatory constraints in developing economies with particular reference to Turkiye, (iii) the economics of non-technical losses and enforcement, and (iv) the role of automatic and rule-based pricing mechanisms supported by empirical evidence.

## 2.1 From cost-based regulation to incentive mechanisms

Traditional electricity regulation relied on rate-of-return (RoR) or cost-plus pricing, under which regulated firms are allowed to recover reported operating costs and earn a regulated return on invested capital. While this framework ensures financial viability and continuity of service, it has long been criticized for weak efficiency incentives. Averch and Johnson (1962) demonstrate that when the allowed rate of return exceeds the cost of capital, firms rationally over-invest in capital assets to expand the regulatory rate base, leading to allocative inefficiency. More generally, RoR regulation links future allowed revenues to past cost realizations, encouraging managerial slack and cost inflation rather than innovation or productivity improvement (Leibenstein, 1966; Posner, 1975).

In response, regulatory theory shifted toward incentive-based mechanisms in the 1980s and 1990s. Laffont and Tirole (1986) formalized regulation as a principal–agent problem characterized by asymmetric information, showing that optimal regulatory contracts involve a trade-off between rent extraction and efficiency incentives. High-powered schemes such as price or revenue caps induce cost minimization but allow firms to retain information rents, while cost-plus contracts suppress rents at the expense of efficiency. These insights laid the conceptual foundation for price-cap regulation. Subsequent empirical work highlights that alternative incentive designs generate different welfare outcomes: comparing price-cap and revenue-cap regimes, Campbell (2018) shows that price caps tend to provide stronger consumer protection under inflationary conditions, while revenue caps may lead to higher prices and welfare losses when demand is price-elastic or marginal costs rise.

The most prominent application of incentive regulation is the RPI-X price-cap regime, pioneered in the United Kingdom. Littlechild (1983) proposed decoupling profits from realized costs by allowing regulated prices to evolve according to a pre-specified rule rather than discretionary cost reviews. Under RPI-X, nominal tariffs are permitted to rise with inflation (Retail Price Index) minus an efficiency factor intended to capture expected productivity gains. By committing ex ante to an index-based rule, regulators reduce reliance on detailed cost audits, mitigate information asymmetry, and constrain discretionary intervention (Jamison, 2014). Within the regulatory period, firms retain gains from cost reductions, strengthening incentives for efficiency.

However, the effectiveness of incentive regulation depends critically on implementation. Calibrating the efficiency factor requires benchmarking and performance comparisons across firms, which are themselves sensitive to data quality, heterogeneity, and strategic behavior (Jamasb and Pollitt, 2000). Advanced benchmarking techniques can partially address information asymmetry but may also introduce disputes over model specification and exogenous cost drivers (Kuosmanen, 2012). Evidence from European electricity reforms further indicates that incentive-based schemes deliver heterogeneous outcomes across countries, reflecting differences in regulatory institutions, political commitment, and market maturity (Jamasb and Pollitt, 2005). Consequently, while incentive regulation is theoretically superior to cost-based regimes, practical outcomes depend heavily on institutional capacity and regulatory credibility.

## 2.2 Regulatory constraints in developing economies and Turkiye

The application of incentive regulation in developing and emerging economies is complicated by institutional weaknesses and political constraints. Once large infrastructure investments are sunk, governments may face incentives to suppress prices below long-run cost to pursue distributional or macroeconomic objectives, a dynamic described by the “obsolescing bargain” (Vernon, 1971). Empirical evidence suggests that state ownership, weak regulatory independence, and political interference are associated with chronic underpricing and inefficient subsidy schemes in the electricity sector (Erdogdu, 2014).

Turkiye illustrates these challenges. Although the legal framework for electricity reform aligned with European Union standards, implementation has been uneven. Erdogdu (2007) documents that continued state intervention and tariff suppression limited the effectiveness of liberalization efforts. Computable general equilibrium analyses indicate that efficiency gains from reform depend critically on cost-reflective pricing and the elimination of cross-subsidies, conditions only partially satisfied in practice (Akkemik and Oğuz, 2011). Moreover, privatization of distribution networks without transparent and predictable tariff methodologies risks replacing public monopolies with private ones, yielding limited welfare improvements (Bagdadioglu and Odyakmaz, 2009). These findings underscore that tariff design in Turkiye cannot be evaluated purely through the lens of textbook incentive regulation, but must explicitly account for political economy constraints and institutional capacity.

## 2.3 Non-technical losses and regulatory design

A critical distinction between developed and developing electricity markets concerns the prevalence of non-technical losses (NTL), particularly electricity theft. In many emerging economies, theft is not a marginal operational issue but a systemic regulatory failure. If theft losses are fully passed through to consumers, utilities have little incentive to invest in enforcement and network modernization. Conversely, overly aggressive loss-reduction targets can threaten financial viability and deter investment (Antmann, 2009; Smith, 2004).

The literature emphasizes that technological solutions such as smart meters are insufficient without appropriate economic incentives (Depuru et al., 2011). Moreover, tariff increases can exacerbate theft by reducing affordability, creating a feedback loop between higher prices and higher losses (Di Bella and Grigoli, 2017; Jamil and Ahmad, 2019). These dynamics imply that theft costs should be treated separately from standard network charges and managed through explicit performance incentives rather than opaque pass-through mechanisms. Transparent treatment of NTL is therefore a prerequisite for credible and equitable tariff regulation.

## 2.4 Automatic and rule-based pricing mechanisms

Given the limitations of discretionary tariff setting, a growing body of literature advocates automatic or rule-based pricing mechanisms. Evidence from petroleum and energy markets shows that ad hoc pricing decisions amplify volatility, weaken fiscal discipline, and obscure subsidy costs, whereas automatic pricing formulas depoliticize price adjustments and improve transparency (Coady et al., 2006). By committing ex ante to observable indices, governments credibly signal that prices are driven by economic fundamentals rather than political discretion (Kojima, 2016).

A central motivation for rule-based tariffs is inflation. When electricity prices are adjusted infrequently through administrative decisions, high inflation rapidly erodes real revenues, creating implicit consumer subsidies and undermining cost recovery. Cross-country evidence indicates that regulated electricity tariffs often fail to keep pace with inflation and fall short of covering long-run costs, contributing to underinvestment and deferred maintenance (Foster and Witte, 2020). Delayed adjustments tend to culminate in abrupt and socially contentious price resets rather than smooth and predictable tariff paths.

Wholesale electricity prices and exchange-rate movements further complicate tariff design, particularly in systems reliant on imported fuels. Empirical studies document asymmetric pass-through of wholesale prices to retail tariffs (Mirza and Bergland, 2012). In Turkiye, wholesale electricity prices respond strongly to exchange-rate depreciation and fossil fuel prices, reflecting the structure of the generation mix (Catik, 2020). Similar dynamics are observed in other import-dependent economies, where exchange-rate shocks feed into electricity prices and contribute to broader inflationary pressures (Khinsamone et al., 2025).

The literature also highlights a trade-off between cost reflectivity and price stability. While dynamic pricing improves allocative efficiency by better reflecting the time-varying costs of electricity provision (Freier and von Loessl, 2022), political resistance to volatility often leads to price smoothing (Borenstein, 2005). Joskow (2008) argues that effective regulatory design must balance these competing objectives by embedding cost signals within stable and credible pricing rules.

Hybrid approaches seek to reconcile efficiency and equity by combining automatic tariff rules with explicit fiscal transfers to protect vulnerable consumers, rather than suppressing prices below cost (Komives et al., 2005). Evidence from Turkiye’s motor fuel market suggests that automatic pricing reduced informality and improved allocative efficiency (Erdogdu, 2025), reinforcing the case for similar mechanisms in electricity tariffs.

## 2.5 Empirical foundations and literature gap

Empirically, long-run relationships between energy prices and macroeconomic drivers are commonly analyzed using cointegration-based time-series models. The Autoregressive Distributed Lag (ARDL) framework is particularly attractive because it accommodates variables with mixed orders of integration and jointly estimates short-run dynamics and long-run equilibria (Pesaran et al., 2001). Applications span a wide range of contexts, including cross-country energy demand and growth (Narayan and Smyth, 2008), electricity consumption and economic activity (Apergis and Payne, 2011), and wholesale market structure (Pradhan et al., 2021).

Despite the richness of this literature, few studies integrate incentive regulation, non-technical loss management, and automatic pricing into a single coherent tariff methodology tailored to high-inflation, high-theft environments. Existing work either emphasizes political economy considerations without operational rules or technocratic optimization without institutional realism. This study addresses that gap by developing an empirically grounded, fully rule-based electricity tariff methodology for Turkiye.

# 3 Regulated electricity tariff setting system in Turkiye

Turkiye’s regulated electricity tariffs are established under the framework of Electricity Market Law No. 6446 and detailed secondary legislation, with the Energy Market Regulatory Authority (EMRA/EPDK) serving as the independent body responsible for methodology design and oversight. The system operates primarily on a cost-of-service basis supplemented by performance-based incentives, differing from a purely competitive pricing model. The tariffs for natural monopolies—specifically transmission and distribution—are determined using a revenue cap methodology, while retail tariffs for non-eligible or low-consumption consumers follow a price cap approach. The fundamental legal requirement is that regulated tariffs must reflect all legitimate costs associated with the relevant activity, including investment and operating expenditures, while prohibiting the inclusion of costs unrelated to the market activity.

For the transmission activity, the state-owned operator TEIAS prepares a single national transmission tariff applicable equally to all users of the grid. This tariff is calculated to recover the approved revenue requirement, which includes the costs of network expansion, system operation, depreciation, and a return on the regulated asset base. The revenue cap model used here ensures that TEIAS recovers its fixed and variable costs regardless of the actual volume of energy transmitted, decoupling the operator’s financial viability from demand fluctuations and allowing for sustained investment in the high-voltage grid.

In the distribution sector, each of the twenty-one regional private companies proposes a tariff to cover the full costs of delivering power within their respective zones. These costs typically encompass capital investment, maintenance, and operating expenses. A pivotal and unique component of the Turkish distribution methodology is the regulatory treatment of “technical and non-technical losses.” While technical losses refer to the physical dissipation of energy in the lines, the term “non-technical loss” is effectively a regulatory definition for widespread electricity theft, which constitutes a significant challenge in certain regions of the country. Rather than allowing distribution companies to pass the full cost of this theft onto consumers, EMRA sets declining target loss ratios for each region. Companies are allowed to recover loss costs only up to these target levels. This mechanism places the financial burden of theft exceeding the target directly on the distribution companies, thereby creating an economic incentive for them to combat illegal usage and improve grid efficiency. Conversely, companies that succeed in reducing theft below the target are permitted to retain the savings as additional profit.

Retail tariffs are bifurcated based on consumer eligibility and consumption volume to facilitate the transition to a competitive market. For captive consumers and eligible consumers with low consumption who have not chosen a new supplier, the incumbent “Assigned Supply Companies” apply a regulated retail tariff. This tariff is designed to cover the full cost of supply, including the weighted average cost of bulk energy often procured from the public generation company EUAS, renewable energy support costs, and retail service costs such as billing and customer service. The regulator also includes a fixed net profit margin to ensure a reasonable return. EMRA reviews these cost components to verify that only activity-related expenses are included in the final price paid by households and small businesses.

A distinct Last Resort Supply Tariff (LRST/SKTT) applies in the Turkish electricity market to high-consumption consumers who exceed the eligibility threshold for regulated retail tariffs and are therefore required to procure electricity from the competitive market, but who have not concluded a bilateral supply contract. For these consumers, the LRST/SKTT replaces the standard regulated retail tariff and serves as a default supply mechanism ensuring continuity of service while preserving competitive market incentives.

Under the current regulatory implementation, the LRST/SKTT active energy unit price is calculated on a monthly basis using a market-indexed formula that directly reflects wholesale electricity prices and renewable energy support costs. The operative pricing rule applied by EMRA can be written as

$$\text{SKTT}_t = (\text{PTF}_t + \text{YEKDEM}_t) \times K$$

where $\text{PTF}_t$ denotes the monthly weighted average Market Clearing Price formed in the day-ahead electricity market operated by Energy Exchange Istanbul, $\text{YEKDEM}_t$ represents the per-unit renewable energy support cost allocated to consumers under the Renewable Energy Support Mechanism, and $K$ is the regulatory coefficient determined by EMRA. In contrast to earlier cost-based or fixed-price retail tariffs, this formulation exposes LRST/SKTT consumers directly to wholesale price dynamics.

In the current regime, EMRA has set the coefficient $K$ at 1.05 for high-consumption residential users and 1.0938 for commercial and industrial consumers, implying an explicit markup over the sum of wholesale market prices and renewable support costs. As a result, month-to-month variation in the LRST/SKTT is driven primarily by fluctuations in the market clearing price and YEKDEM cost components, while the coefficient itself remains fixed unless revised by an EMRA Board decision.

The economic rationale of the LRST/SKTT is explicitly strategic. By construction, the tariff is designed to remain systematically above the expected cost of electricity procured through competitive bilateral contracts. This ensures that the LRST/SKTT does not function as a permanent shelter for large consumers and instead operates as a temporary fallback mechanism. In doing so, the tariff framework reinforces the segmentation of the Turkish electricity market by shielding small consumers from wholesale price volatility while compelling eligible large users to actively participate in the competitive retail market, negotiate supply contracts, and internalize market-based price signals.

Throughout this process, EMRA exercises oversight through a system of correction mechanisms. Since tariffs are set based on ex-ante forecasts for inflation, demand, and investment, deviations are inevitable. The methodology includes specific components to reconcile these differences ex-post. If a company collects more revenue than its allowed cap due to volume fluctuations or fails to execute its approved investment budget, the difference is returned to consumers in future tariff periods through these correction factors. This ensures that the financial outcomes for regulated entities align with the regulatory targets and that consumers are protected from forecasting errors or under-investment by the utilities.

Taken together, these features of the current cost-based tariff system point to a deeper institutional limitation rather than a sequence of correctable implementation flaws. In the presence of persistent information asymmetry, neither more detailed cost auditing nor tighter ex post correction mechanisms can eliminate incentives for cost inflation, discretionary intervention, or opacity. Alternative regulatory approaches—such as engineering-based benchmarking, international yardstick comparisons, or pure wholesale price indexation—each fail along at least one critical dimension: verifiability, volatility control, or political insulation. These constraints sharply narrow the feasible design space for tariff reform. A viable alternative must rely exclusively on publicly observable variables, adjust automatically to underlying cost conditions, and operate without discretionary parameter changes. This requirement motivates a rule-based tariff formulation in which regulated electricity prices are determined by a transparent, data-driven adjustment rule rather than administrative cost approval. The next section develops such a framework formally.

# 4 Data description and empirical strategy

## 4.1 Dataset construction and variable definitions

This study employs a monthly time-series dataset constructed to capture the key price-formation channels relevant for regulated residential electricity tariffs in Turkiye. The sample spans the period from January 2011 to the most recent available observation, May 2026, aligning all variables to a common monthly frequency. The consumer price index (CPI), reported with 2025 as the reference year, is obtained from TurkStat (2026) and serves as a broad measure of economy-wide inflationary pressures. CPI is included to reflect cost pass-through mechanisms operating through wages, services, and other non-energy inputs that influence regulated electricity pricing over time.

The monthly weighted average market clearing price (MCP) is calculated from day-ahead wholesale electricity prices, weighted by the relevant market volumes, and is sourced from EXIST (2025). MCP captures short-run marginal cost conditions in the electricity market, including fuel prices, generation mix, and system constraints, and represents the primary wholesale price signal faced by electricity suppliers. The nominal USD/TRY exchange rate is taken from the CBRT (2025). The exchange rate is included as a theoretically relevant variable given Turkiye’s reliance on imported energy inputs and foreign-currency-denominated costs in electricity generation. Its role in the tariff formation process is treated as an empirical question rather than imposed ex ante.

The dependent variable is the monthly pre-tax electricity bill for a representative residential household. This calculation assumes an average daily consumption of 10 kWh (300 kWh per month) and an average subsidy rate of 56%[1] (MENR, 2024). The bill series is constructed by the author on the basis of official electricity tariff schedules published by the Turkish energy market regulator (EMRA, 2025b). The calculation reflects the regulated unit prices and tariff blocks applicable in each month and excludes taxes and other non-tariff charges, thereby isolating the regulated pricing component of electricity consumption. Fixing consumption at 300 kWh allows the analysis to focus on tariff dynamics rather than quantity effects.

[1] The 56% subsidy rate is an approximation. Since true supply costs are not publicly disclosed, the rate cannot be computed with precision. According to public statements by the Turkish Minister of Energy and Natural Resources (November 2024), subsidies cover roughly 60% of electricity bills for low-consumption households and about 40% for higher usage levels. In practice, subsidy rates shown on electricity bills are calculated as the difference between the LRST/SKTT and the regulated bill, rather than actual costs. As the LRST varies monthly with wholesale prices and renewable support costs, the implied subsidy rate fluctuates over time. The 56% figure therefore represents a reasonable sample-period average.

A clarification is necessary regarding the relationship between the constructed bill series and the wholesale market clearing price. The dependent variable is not generated mechanically by inserting MCP into an accounting formula. It is constructed from official regulated tariff schedules for a fixed representative consumption quantity, with taxes and other non-tariff charges excluded. At the same time, the broader institutional environment of electricity pricing in Turkiye implies that wholesale market conditions may enter tariff outcomes indirectly through procurement costs, LRST/SKTT reference values, subsidy calculations, and regulatory adjustment decisions. The MCP variable should therefore be understood as an observable wholesale-cost proxy that captures both market-cost pressure and its institutional pass-through into regulated tariffs. This distinction is important because the estimated MCP coefficient is not a purely mechanical identity, but neither should it be interpreted as a clean causal effect independent of the tariff-setting framework.

All monetary variables are expressed in nominal Turkish lira. Fig. 1 illustrates the evolution of the representative pre-tax electricity bill, CPI and MCP over time, providing visual evidence of their divergent dynamics, particularly during periods of heightened inflation and wholesale price volatility.

These variables constitute the initial information set for the modeling framework developed in the next section. While all series are theoretically motivated candidates for inclusion in a rule-based tariff formulation, the admissibility of each variable—and the form in which it enters the tariff rule—is determined through the empirical specification and diagnostic procedures presented in Section 5.

## 4.2 Modeling approach

The monthly pre-tax electricity bill for a representative residential consumer using 300 kWh in month $t_t$, denoted $p_t$, evolves in response to contemporaneous economic cost drivers. Let $cpi_t$ denote the consumer price index, $mcp_t$ the day-ahead market clearing price, and $usd_t$ the USD/TRY exchange rate. At this stage, these variables are treated as candidate cost drivers, and the retained set of variables is determined in the course of the applied analysis. The dynamics relating $p_t$ to its lagged values and to these cost drivers are described by the general autoregressive distributed lag model

$$p_t = \alpha_0 + \sum_{i=1}^{p} \phi_i p_{t-i} + \sum_{j=0}^{q_1} \theta_j^{(1)} cpi_{t-j} + \sum_{k=0}^{q_2} \theta_k^{(2)} mcp_{t-k} + \sum_{l=0}^{q_3} \theta_l^{(3)} usd_{t-l} + u_t \tag{1}$$

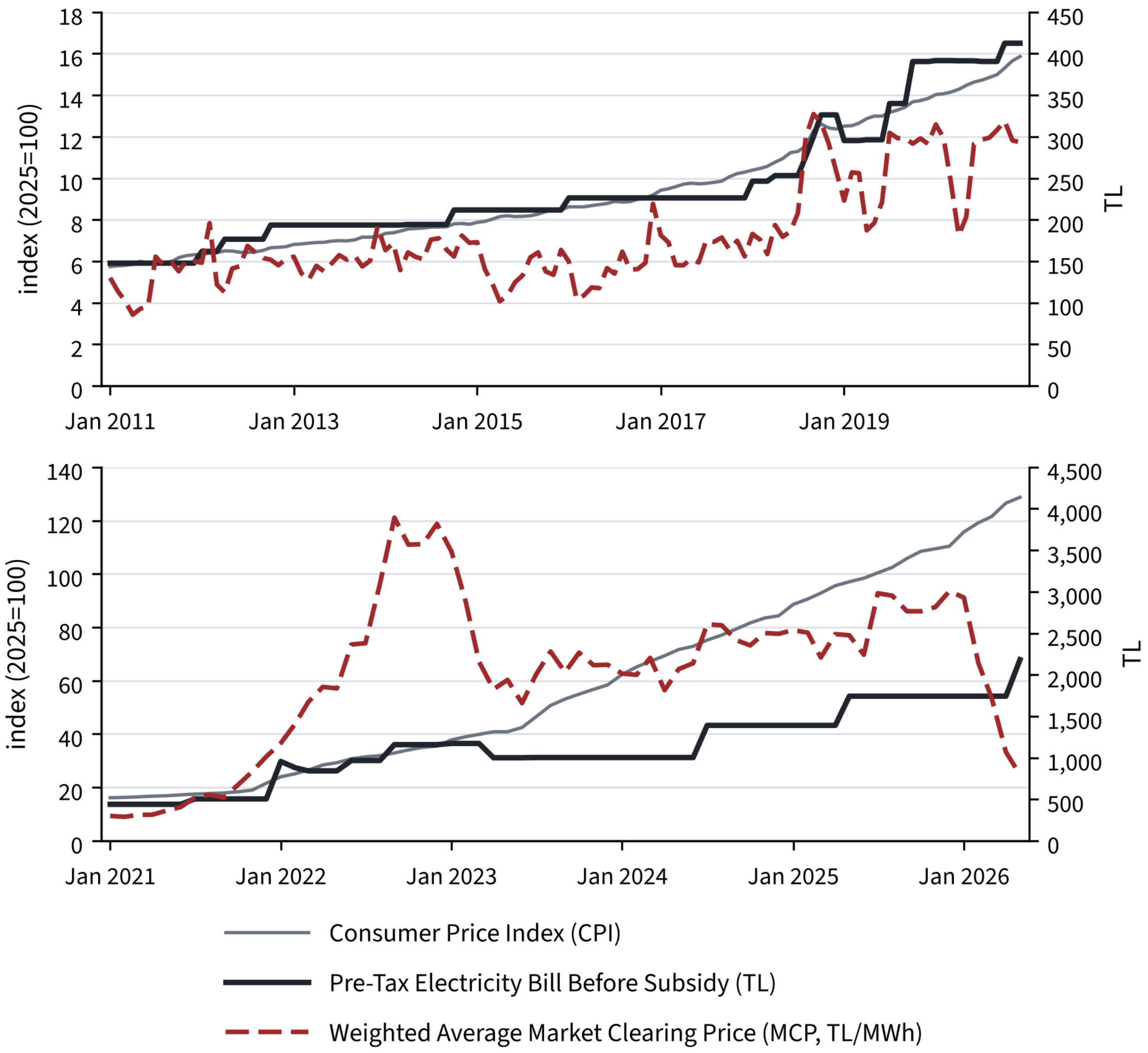

**Fig. 1.** Monthly evolution of the representative pre-tax electricity bill before subsidy, CPI, and weighted average MCP, 2011–2026.

**Note:** CPI is reported using 2025 as the reference year. The representative pre-tax electricity bill before subsidy and the weighted average market clearing price are expressed in nominal Turkish lira. The figure is split into two panels to improve readability across periods with different price levels.

Because the dependent variable represents the bill for a fixed monthly consumption quantity $Q = 300$, economic consistency requires that the bill be zero whenever consumption is zero. This eliminates the possibility of fixed charges in the model, leading to the economic restriction

$$\alpha_0 = 0 \tag{2}$$

Furthermore, the electricity bill must increase (not decrease) when any underlying cost component rises. This monotonicity requirement implies the long-run coefficients must satisfy

$$\beta_{cpi} > 0, \quad \beta_{mcp} > 0, \quad \beta_{usd} > 0 \tag{3}$$

The long-run equilibrium associated with (1), assuming stability of the autoregressive polynomial, is given by

$$p_t = \beta_{cpi}\, cpi_t + \beta_{mcp}\, mcp_t + \beta_{usd}\, usd_t + \varepsilon_t \tag{4}$$

where the long-run multipliers are defined by

$$\beta_{cpi} = \frac{\sum_{j=0}^{q_1} \theta_j^{(1)}}{1 - \sum_{i=1}^{p} \phi_i}, \quad \beta_{mcp} = \frac{\sum_{k=0}^{q_2} \theta_k^{(2)}}{1 - \sum_{i=1}^{p} \phi_i}, \quad \beta_{usd} = \frac{\sum_{l=0}^{q_3} \theta_l^{(3)}}{1 - \sum_{i=1}^{p} \phi_i} \tag{5}$$

Since $p_t = Q \cdot \pi_t$, where $\pi_t$ is the implied per-kWh tariff, we have

$$\pi_t = \frac{p_t}{Q} \tag{6}$$

This transformation represents a normalization of the estimated monthly bill by fixed consumption, rather than a separately estimated pricing equation. Substituting (4) into (6) yields the long-run unit-price rule

$$\pi_t = \frac{\beta_{cpi}}{Q} cpi_t + \frac{\beta_{mcp}}{Q} mcp_t + \frac{\beta_{usd}}{Q} usd_t + \frac{\varepsilon_t}{Q} \tag{7}$$

A stable ARDL representation requires

$$\left(1 - \sum_{i=1}^{p} \phi_i z^i\right) \neq 0 \text{ for all } |z| = 1 \tag{8}$$

ensuring the existence of the long-run solution.

Before an ARDL specification can be meaningfully estimated, the integration orders of $p_t$, $cpi_t$, $mcp_t$, and $usd_t$ must be assessed. Each series is examined using the augmented Dickey–Fuller regression

$$\Delta x_t = \gamma x_{t-1} + \sum_{i=1}^{L} \psi_i \Delta x_{t-i} + \eta_t \tag{9}$$

with the null hypothesis (unit root)

$$H_0 : \gamma = 0 \tag{10}$$

Provided each variable is I(0) or I(1), the ARDL framework remains applicable without pre-differencing. Under the assumption of cointegration, Eq. (1) admits the error-correction representation

$$\begin{aligned} \Delta p_t = {} & \lambda \left( p_{t-1} - \beta_{cpi}\, cpi_{t-1} - \beta_{mcp}\, mcp_{t-1} - \beta_{usd}\, usd_{t-1} \right) + \sum_{i=1}^{p-1} \rho_i \Delta p_{t-i} \\ & + \sum_{j=0}^{q_1-1} \delta_j^{(1)} \Delta cpi_{t-j} + \sum_{k=0}^{q_2-1} \delta_k^{(2)} \Delta mcp_{t-k} + \sum_{l=0}^{q_3-1} \delta_l^{(3)} \Delta usd_{t-l} + \nu_t \end{aligned} \tag{11}$$

where the adjustment parameter satisfies

$$\lambda < 0 \tag{12}$$

indicating convergence to long-run equilibrium.

The presence of a long-run equilibrium relationship is assessed using the Pesaran–Shin–Smith bounds testing approach (which examines the joint hypothesis below) applied to the unrestricted error-correction representation, under a specification without an intercept or deterministic trend in the long-run relationship, consistent with the zero-bill normalization.

$$H_0 : \beta_{cpi} = \beta_{mcp} = \beta_{usd} = 0 \tag{13}$$

via an $F$-statistic computed from the unrestricted ECM. If $F$ exceeds the appropriate upper bound, the variables are deemed cointegrated. Complementary stability assessment can be based on the recursive residual sequence $w_t$, where

$$w_t = \frac{p_t - \widehat{p_{t,t-1}}}{\widehat{\sigma_{t-1}}} \tag{14}$$

and the associated cumulative sum statistic

$$CUSUM_t = \sum_{s=1}^{t} w_s \tag{15}$$

whose behavior relative to theoretical boundaries provides information about structural stability.

Additional diagnostic conditions relevant to admissible ARDL specifications include the absence of serial correlation in residuals, which is formally expressed as

$$E[u_t u_{t-h}] = 0 \quad \text{for all } h > 0 \tag{16}$$

and homoskedastic disturbances,

$$Var(u_t) = \sigma^2 \tag{17}$$

As shown above, the time-series properties of the variables and the existence of a long-run relationship are evaluated using standard unit-root and cointegration concepts. These conditions are introduced as specification and admissibility criteria guiding model selection, rather than as maintained assumptions about the true data-generating process. The resulting theoretical restrictions inform the specification choices applied in the next section, where the empirical implementation determines which variables, lag structures, and constraints yield an economically meaningful and statistically robust rule-based tariff formulation. At this stage, the consumer price index (CPI), the market clearing price (MCP), and the USD/TRY exchange rate enter the analysis as theoretically motivated candidate cost drivers; the determination of which of these variables constitute valid components of the tariff rule is left explicitly to the empirical analysis that follows.

It is important to emphasize that the modeling restrictions imposed in this section are not merely technical conveniences but reflect explicit regulatory design principles. The zero-intercept condition rules out fixed charges that would obscure marginal cost signals; the monotonicity constraint ensures that tariffs respond predictably to underlying cost pressures; and the error-correction structure formalizes gradual adjustment rather than discretionary smoothing. These restrictions collectively embed transparency, predictability, and political insulation directly into the pricing rule. While their economic admissibility is established within the ARDL framework, their institutional implications for regulatory governance are evaluated in Section 6. The empirical analysis that follows therefore serves not only to estimate parameters, but to assess whether such a rule-based architecture is feasible in practice.

The framework developed here provides a generic rule-design methodology for transparent end-user tariff formation, rather than a country-specific formula mechanically transferable from Turkiye to other jurisdictions. Its general element is the use of observable, regularly updated cost drivers to determine a rule-based pre-tax end-user electricity bill and to separate tariff formation from subsidy policy. Its country-specific element is the choice and calibration of those drivers. In the Turkish application, CPI and MCP are used because they are publicly available, frequently updated, and closely connected to inflationary and wholesale-market pressures. Importantly, the proposed formula is not a wholesale-price rule to which transmission, distribution, retail supply, renewable-support costs, technical losses, or other regulated charges would subsequently be added. Rather, it is designed as a pre-tax end-user tariff formula whose resulting bill represents the total regulated electricity charge payable before taxes and explicit subsidies. The subsequent allocation of this formula-based revenue among generation, transmission, distribution, retail supply, loss compensation, and other sectoral cost categories is a separate regulatory settlement and revenue-distribution issue, which may be handled through benchmarking, auctions, revenue-sharing rules, or other regulatory mechanisms. The regulator may determine how the formula-based revenue is distributed among market participants, but it should not add further non-tax charges on top of the amount generated by the rule. The empirical rule estimated here should therefore be understood as an illustrative end-user tariff benchmark for transparent tariff adjustment, not as a component-by-component cost-allocation model.

Another concern is possible endogeneity between CPI and regulated electricity tariffs. Since electricity prices enter the consumer price index, a feedback channel may exist from regulated tariffs to measured inflation. In the present application, this concern is mitigated but not completely eliminated by the use of a representative electricity bill as the dependent variable, the monthly aggregate CPI as a broad macroeconomic cost indicator, and robustness checks that include a lagged-CPI specification. The lagged-CPI results are particularly relevant because they reduce the role of contemporaneous feedback from the electricity tariff to CPI while preserving the estimated positive relationship between inflation and the rule-based tariff benchmark. Nevertheless, the estimates should be interpreted as reduced-form calibration parameters for a transparent tariff benchmark rather than as structural causal effects of CPI on electricity prices. A regulatory-grade implementation could further address this issue by using lagged inflation, inflation excluding regulated energy prices, or other externally determined cost indices where available.

# 5 Empirical estimation and robustness check

This section presents the empirical implementation of the rule-based tariff formulation framework developed in the preceding sections. All econometric estimations were conducted using StataNow 19, and the results provide a comprehensive evaluation of how regulated residential electricity prices respond to fundamental macroeconomic cost drivers.

The dataset spans from January 2011 to May 2026, providing a monthly time-series dimension with which to capture different tariff, inflation, and wholesale-price regimes. Before specifying the Autoregressive Distributed Lag (ARDL) model, it is essential to determine the integration order of the variables: the monthly pre-tax bill (*price_pt*), the Consumer Price Index (*cpi*), the USD/TRY exchange rate (*usd*), and the Market Clearing Price (*mcp*).

As demonstrated in Table 1, all variables are non-stationary in their levels, as we fail to reject the null hypothesis of a unit root at conventional significance levels. This non-stationarity is visually apparent in Fig. 1, which shows the evolution of the representative pre-tax electricity bill (*price_pt*). The series remains remarkably flat for nearly a decade before entering a period of high volatility and frequent upward adjustments starting around 2021. Fig. 1 also plots *cpi* and *mcp* over the same period. Both series exhibit strong upward trends and significant volatility, particularly *mcp*, which experienced dramatic spikes during the global energy crisis.

**Table 1.** Augmented Dickey–Fuller unit root tests in levels.

| Variable | ADF test statistic | MacKinnon *p*-value | Conclusion at 5% level |
| --- | --- | --- | --- |
| Monthly pre-tax electricity bill before subsidy *(price_pt)* | 1.603 | 0.9979 | Non-stationary; fail to reject unit root |
| Consumer price index *(cpi)* | 1.662 | 0.9980 | Non-stationary; fail to reject unit root |
| USD/TRY exchange rate *(usd)* | 2.340 | 0.9990 | Non-stationary; fail to reject unit root |
| Market clearing price *(mcp)* | −1.562 | 0.5027 | Non-stationary; fail to reject unit root |

**Notes:** The null hypothesis is that the series has a unit root. Tests are conducted in levels with 12 monthly lags and an intercept. The 5% critical value is −2.885.

Before estimating the ARDL specifications, Table 2 examines the degree of linear association among the candidate cost drivers. The correlation matrix shows strong co-movement among the three variables: the correlation between USD/TRY and CPI is 0.9855, between USD/TRY and MCP is 0.8504, and between CPI and MCP is 0.7829. Variance inflation factor diagnostics point in the same direction, with VIF values of 79.00 for USD/TRY, 56.50 for CPI, and 5.86 for MCP. These results indicate substantial multicollinearity, especially between USD/TRY and CPI and, to a lesser extent, between USD/TRY and MCP. Accordingly, the subsequent ARDL results should not be interpreted as evidence that exchange-rate movements are economically irrelevant for electricity tariff formation. Rather, they suggest that the independent long-run contribution of USD/TRY is difficult to identify once CPI and MCP are included, because exchange-rate pass-through is likely already reflected in wholesale electricity prices and broader inflationary dynamics.

**Table 2.** Correlation matrix and VIF diagnostics for candidate cost drivers.

| Variable | Correlation with CPI | Correlation with MCP | Correlation with USD/TRY | VIF |
| --- | --- | --- | --- | --- |
| CPI | 1.0000 | 0.7829 | 0.9855 | 56.50 |
| MCP | 0.7829 | 1.0000 | 0.8504 | 5.86 |
| USD/TRY | 0.9855 | 0.8504 | 1.0000 | 79.00 |

**Notes:** Correlations are pairwise Pearson correlations among the candidate cost drivers. VIF values are obtained from an auxiliary OLS regression including CPI, MCP, and USD/TRY as explanatory variables. High VIF values indicate substantial multicollinearity and support interpreting the USD/TRY result as reflecting overlapping pass-through channels rather than economic irrelevance.

Table 3 reports an unrestricted ARDL model that includes *cpi*, *mcp*, and *usd* as candidate cost drivers. Following the Schwarz Bayesian Criterion (BIC), the optimal lag structure is identified as ARDL(1,1,2,0). This implies the current bill is sensitive to its own first lag, current and lagged inflation, and the current and two past values of the exchange rate.

The unrestricted ARDL model including USD/TRY provides further evidence that the exchange-rate term is difficult to identify separately from CPI and MCP. Although some short-run USD/TRY coefficients are statistically significant, their signs alternate across lags, and the implied long-run contribution is economically unstable. In light of the correlation and VIF diagnostics reported above, this pattern is best interpreted as evidence of collinearity and overlapping pass-through channels rather than as evidence that exchange-rate movements are irrelevant to electricity tariff formation. Because MCP reflects wholesale electricity market conditions, including fuel-cost and currency-related pressures, and CPI captures broader domestic cost dynamics, a separate USD/TRY term does not add a stable independent long-run component to the tariff rule.

**Table 3.** Unrestricted ARDL baseline model including USD/TRY.

| Variable | Coefficient | Std. error | t-statistic | p-value |
| --- | --- | --- | --- | --- |
| Lagged monthly pre-tax electricity bill before subsidy, $price_pt_{(t-1)}$ | −0.7981 | 0.0535 | 14.92 | 0.000 |
| Consumer price index, $cpi_{(t)}$ | −15.7737 | 8.6983 | −1.81 | 0.072 |
| Consumer price index, $cpi_{(t-1)}$ | 19.7747 | 8.7075 | 2.27 | 0.024 |
| USD/TRY exchange rate, $usd_{(t)}$ | −14.7481 | 10.8401 | −1.36 | 0.175 |
| USD/TRY exchange rate, $usd_{(t-1)}$ | 72.7317 | 18.4648 | 3.94 | 0.000 |
| USD/TRY exchange rate, $usd_{(t-2)}$ | −61.1102 | 12.5753 | −4.86 | 0.000 |
| Market clearing price, $mcp_{(t)}$ | 0.0354 | 0.0138 | 2.56 | 0.011 |
| Constant | 20.6989 | 8.7462 | 2.37 | 0.019 |

**Notes:** The dependent variable is the monthly pre-tax electricity bill before subsidy, price_pt. The selected specification is ARDL(1,1,2,0), chosen by BIC from a maximum lag length of 6. Sample period: 2011m7–2026m5. Number of observations = 179. R-squared = 0.9872. Adjusted R-squared = 0.9867. F-statistic = 1882.36. Root MSE = 58.0084.

The unrestricted model also includes a statistically significant constant term. This result is useful econometrically because it allows the model to absorb an average baseline level of the bill not captured by the included cost drivers. However, it is not admissible for the rule-based tariff formulation developed in Section 4.2. Since the dependent variable is the bill for a fixed quantity of electricity consumption, the regulatory rule must imply a zero bill when consumption is zero. A positive intercept would instead introduce a fixed component into the long-run pricing rule and would therefore conflict with the zero-bill normalization. For this reason, the unrestricted model is treated as a diagnostic baseline, while the regulation-compliant specification excludes both the statistically redundant USD/TRY term and the intercept. The tariff rule is therefore estimated as a no-constant ARDL model in which CPI and MCP are the retained cost drivers.

The adjustment parameter reported in Table 4 indicates the monthly speed at which deviations from the rule-based benchmark are corrected. The estimated adjustment coefficient is negative and statistically significant, indicating convergence toward the long-run rule-based relationship. Because the regulation-compliant model is estimated without an intercept or deterministic trend, the corresponding Pesaran–Shin–Smith bounds test (Pesaran et al., 2001) must be evaluated using the no-constant Case 1 critical values rather than the critical values applicable to models with an unrestricted intercept. Using the appropriate Case 1 critical values, the bounds test yields an inconclusive decision at conventional significance levels. Accordingly, the regulation-compliant specification is interpreted as a parsimonious rule-based benchmark supported by statistically significant long-run multipliers and robustness checks, rather than as unequivocal evidence of cointegration under the no-constant bounds test. The final regulation-compliant rule-based benchmark is given below. Because the model is estimated in levels, the coefficients are interpreted as long-run multipliers rather than elasticities.

$$price_pt = 17.3011 \cdot cpi + 0.1623 \cdot mcp$$

**Table 4.** Regulation-compliant ARDL(1,1,0) model without constant.

| Variable | Component | Coefficient | Std. error | Test statistic | p-value |
|---|---|---|---|---|---|
| Lagged monthly pre-tax electricity bill before subsidy, $price_pt_{(t-1)}$ | Adjustment | −0.1009 | 0.0380 | −2.65 | 0.009 |
| Consumer price index, cpi | Long-run coefficient | 17.3011 | 3.3238 | 5.21 | 0.000 |
| Market clearing price, mcp | Long-run coefficient | 0.1623 | 0.0724 | 2.24 | 0.026 |
| Change in consumer price index, $\Delta cpi_{(t)}$ | Short-run coefficient | −2.0553 | 7.6037 | −0.27 | 0.787 |

**Notes:** The dependent variable is the monthly change in the pre-tax electricity bill before subsidy, $\Delta price_pt$. The model is ARDL(1,1,0) without constant. Sample period: 2011m2–2026m5. Number of observations = 184. Root MSE = 61.7670. The corresponding no-constant bounds test uses Case 1 critical values and gives $F = 3.630$ and $t = -2.655$. The bounds-test decision is inconclusive at the 10% and 5% levels. Case 1 is used because the regulation-compliant specification excludes both an intercept and deterministic trend, in line with the zero-bill normalization. The long-run rule implied by this specification is: $price_pt = 17.3011 \times cpi + 0.1623 \times mcp$. The MCP coefficient is interpreted as a reduced-form pass-through coefficient for rule calibration, not as a purely mechanical accounting identity or a structural causal estimate.

The MCP coefficient requires careful interpretation. Since the dependent bill series is constructed from regulated tariff schedules rather than directly from monthly MCP values, the estimated MCP term is not a simple accounting artifact. However, part of the observed association is necessarily institutional: wholesale electricity prices influence the cost environment faced by suppliers and also affect reference values used in subsidy and last-resort supply calculations. The estimated coefficient therefore captures the reduced-form pass-through of wholesale market conditions into the constructed pre-tax bill benchmark, conditional on CPI and the dynamic adjustment structure of the ARDL model. A precise decomposition of the MCP coefficient into mechanical and econometric components would require monthly data on the full tariff build-up and subsidy calculation, which are not publicly available for the entire sample. For this reason, the coefficient is used for transparent rule calibration and policy benchmarking rather than interpreted as a structural causal estimate.

The goodness-of-fit is assessed using Fig. 2, which compares the actual monthly pre-tax electricity bill before subsidy with the rule-based predicted bill. The model captures the broad evolution of the actual series and tracks the main tariff movements associated with inflation and wholesale-price pressures. Fig. 3 provides a complementary visual check: observations cluster around the 45-degree line, indicating that the rule-based benchmark approximates the observed tariff path reasonably well over the full sample. This visual fit should be interpreted together with the diagnostic results reported below, which show that residual deviations remain serially correlated, heteroskedastic, and non-normal.

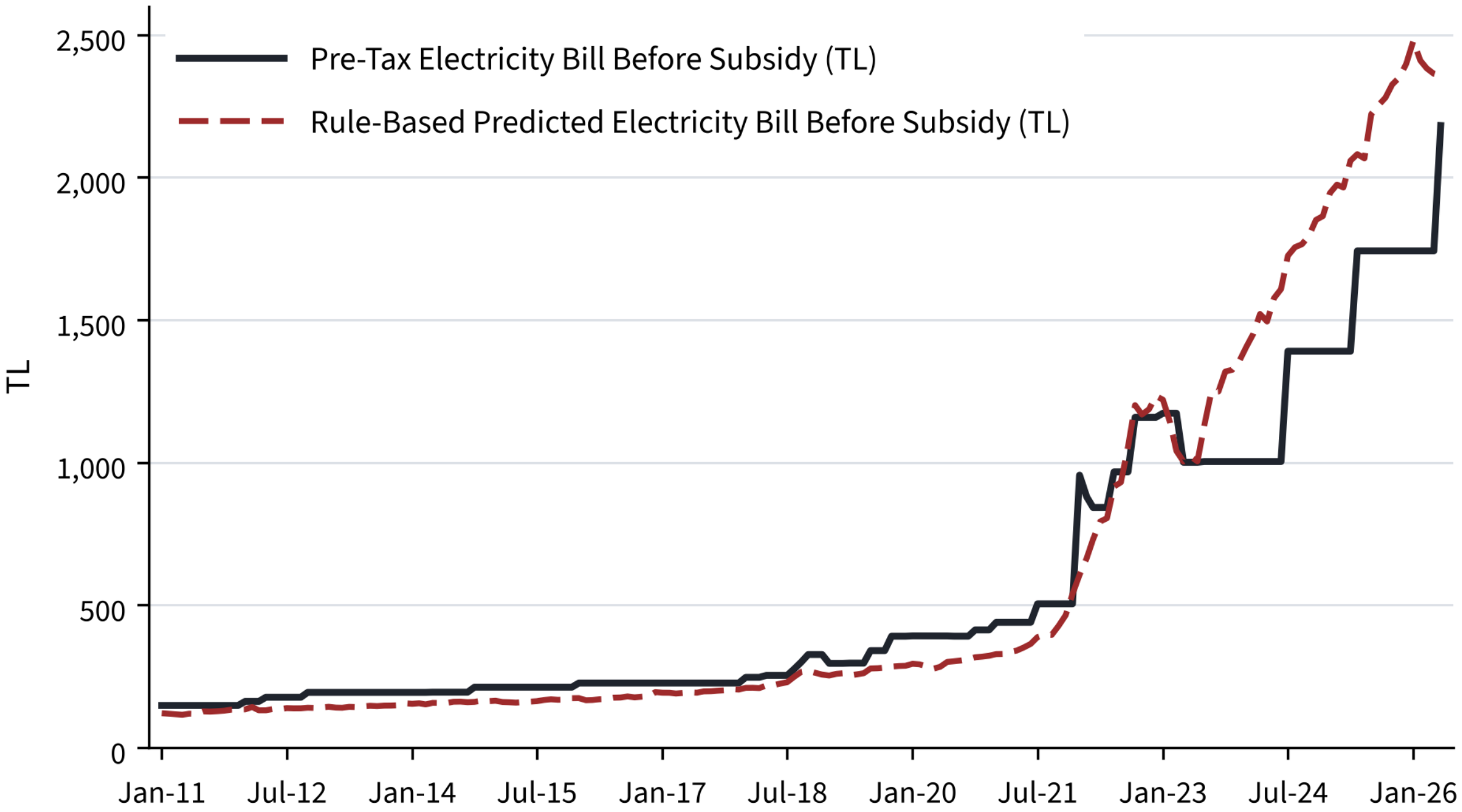

**Fig. 2.** Actual and rule-based predicted monthly pre-tax electricity bill before subsidy, 2011–2026.

**Note:** The rule-based predicted series is generated using the regulation-compliant no-constant ARDL(1,1,0) benchmark reported in Table 4.

The diagnostic results in Table 5 indicate that, although the parsimonious ARDL(1,1,0) model has strong explanatory power, its residuals depart from the classical assumptions of independent, homoskedastic, and normally distributed errors. The Breusch–Godfrey LM test rejects the null of no serial correlation, suggesting that residual deviations are persistent over time. White’s test indicates heteroskedasticity, and Fig. 4 shows that residual dispersion increases markedly after 2020, during the period of heightened wholesale-market and macroeconomic stress. The joint normality test also rejects normally distributed residuals, implying that large deviations from the rule-based benchmark occur more frequently than would be expected under Gaussian errors.

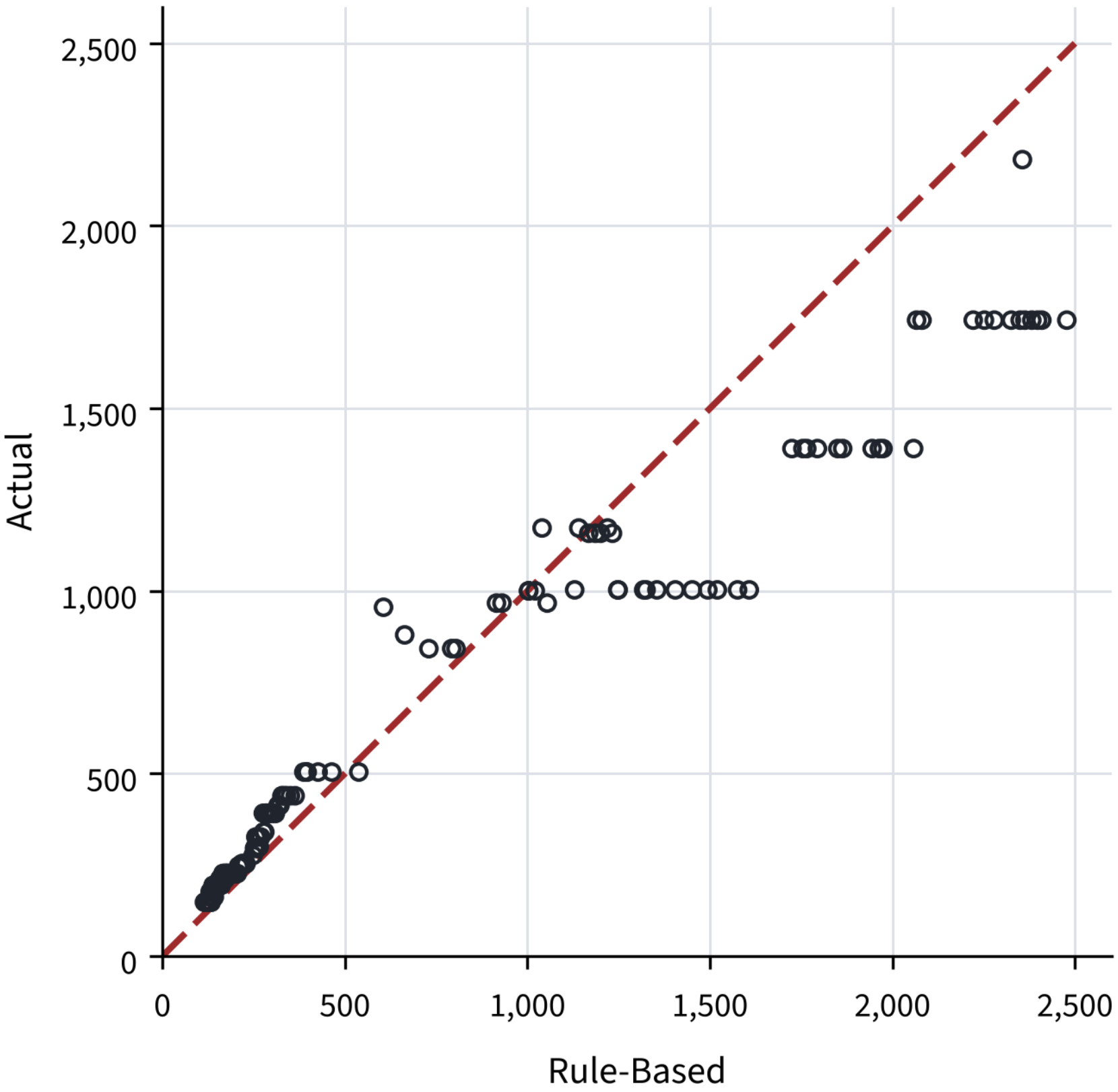

**Fig. 3.** Actual versus rule-based predicted monthly pre-tax electricity bill before subsidy.

**Note:** The 45-degree line represents equality between actual and rule-based predicted values. Observations closer to the line indicate a closer fit of the rule-based benchmark.

**Table 5.** Diagnostic and stability tests for the regulation-compliant ARDL model.

| Diagnostic test | Null hypothesis | Test statistic | p-value / critical value | Result |
| --- | --- | --- | --- | --- |
| Breusch-Godfrey LM test, 12 lags | No serial correlation | $\chi^2(12) = 37.744$ | 0.0002 | Rejected |
| White test | Homoskedasticity | $\chi^2(14) = 83.62$ | 0.0000 | Rejected |
| Cameron-Trivedi skewness component | No skewness | $\chi^2(4) = 15.13$ | 0.0044 | Rejected |
| Cameron-Trivedi kurtosis component | No excess kurtosis | $\chi^2(1) = 3.14$ | 0.0766 | Not rejected at 5% |
| Skewness-kurtosis joint normality test | Residuals are normally distributed | $\chi^2(2) = 147.16$ | 0.0000 | Rejected |
| Recursive CUSUM test | No structural break | 0.5357 | 5% critical value = 0.9479 | Not rejected |

**Notes:** Diagnostics are based on the no-constant regulation-compliant ARDL(1,1,0) model and its equivalent levels-form OLS representation. Sample period: 2011m2–2026m5. Number of observations = 184. The CUSUM test reports the recursive test statistic against the 5% critical value; failure to reject the null indicates no evidence of parameter instability at the 5% level.

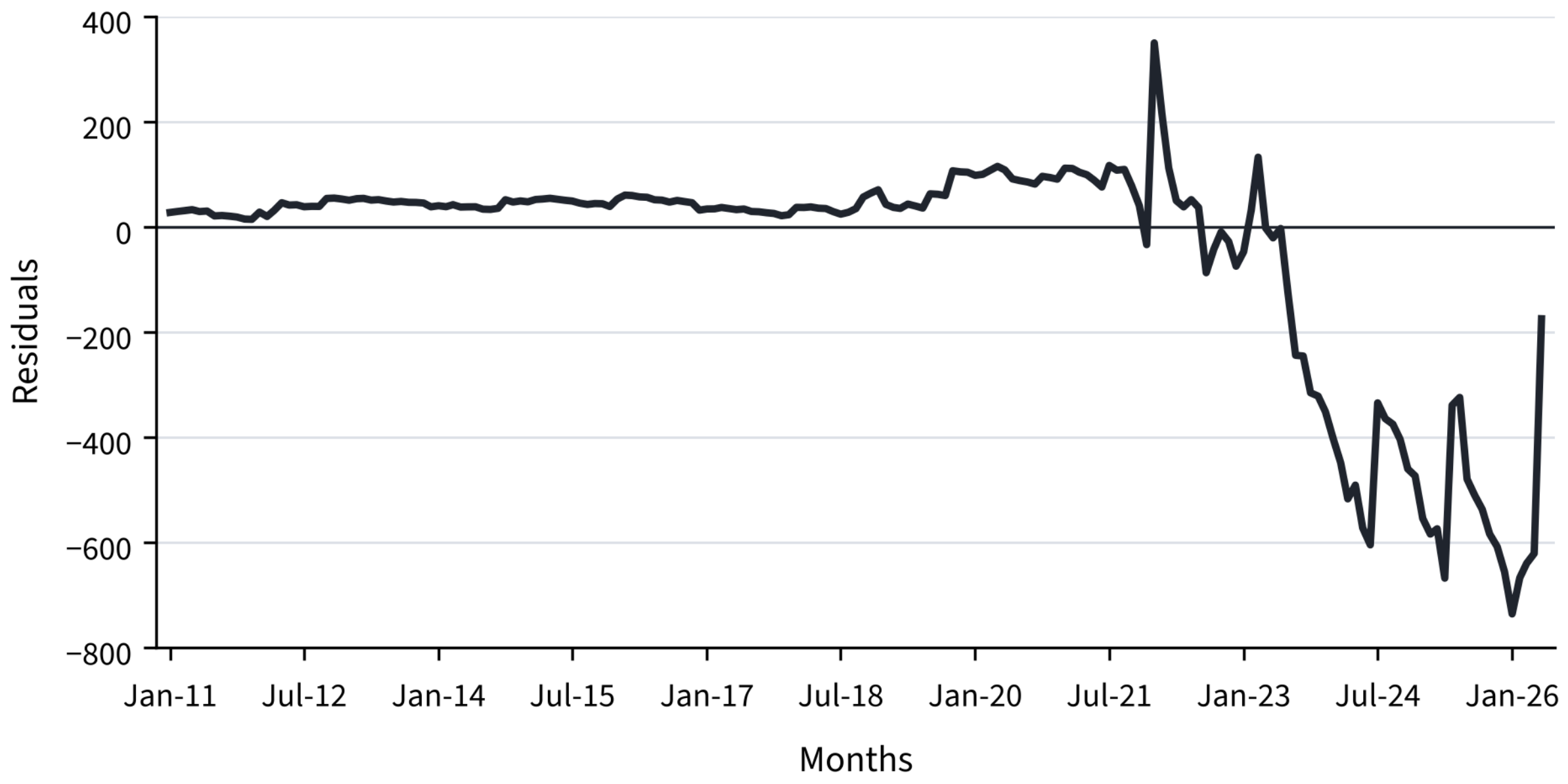

**Fig. 4.** Residuals from the rule-based tariff benchmark.

**Note:** Residuals are calculated as the difference between the actual monthly pre-tax electricity bill before subsidy and the rule-based predicted bill.

These diagnostic patterns are consistent with delayed tariff adjustment and discretionary price smoothing, but they should not be interpreted as conclusive evidence of political intervention. They may also reflect omitted cost components, nonlinear pass-through, regime-dependent adjustment, or remaining model misspecification. At the same time, the recursive CUSUM test reported in Table 5 and illustrated in Fig. 5 does not reject the null of parameter stability. The CUSUM statistic is 0.5357, which is below the 5% critical value of 0.9479. This result suggests that the residual irregularities do not translate into formal evidence of parameter instability in the estimated rule-based relationship.

We test the stability of the estimated relationship by considering alternative lag structures, a log specification, sub-period estimations, a lagged-CPI specification, and rolling-window estimates. As reported in Table 6, the robustness checks generally preserve the positive role of CPI and MCP, although the strength and stability of the relationship vary across specifications and sub-periods. The log-ARDL(1,1,0) specification provides a direct elasticity-based robustness check. In this model, the long-run CPI elasticity is 0.5939 and statistically significant, while the long-run MCP elasticity is 0.1828 and also statistically significant. These estimates indicate that the main qualitative finding is robust to logarithmic transformation: regulated electricity bills respond positively to both inflationary conditions and wholesale market prices. However, because the regulatory rule is designed in levels to preserve the zero-bill normalization and produce a directly implementable tariff benchmark, the log specification is used only as a robustness check and not as the basis for the proposed rule-based formula.

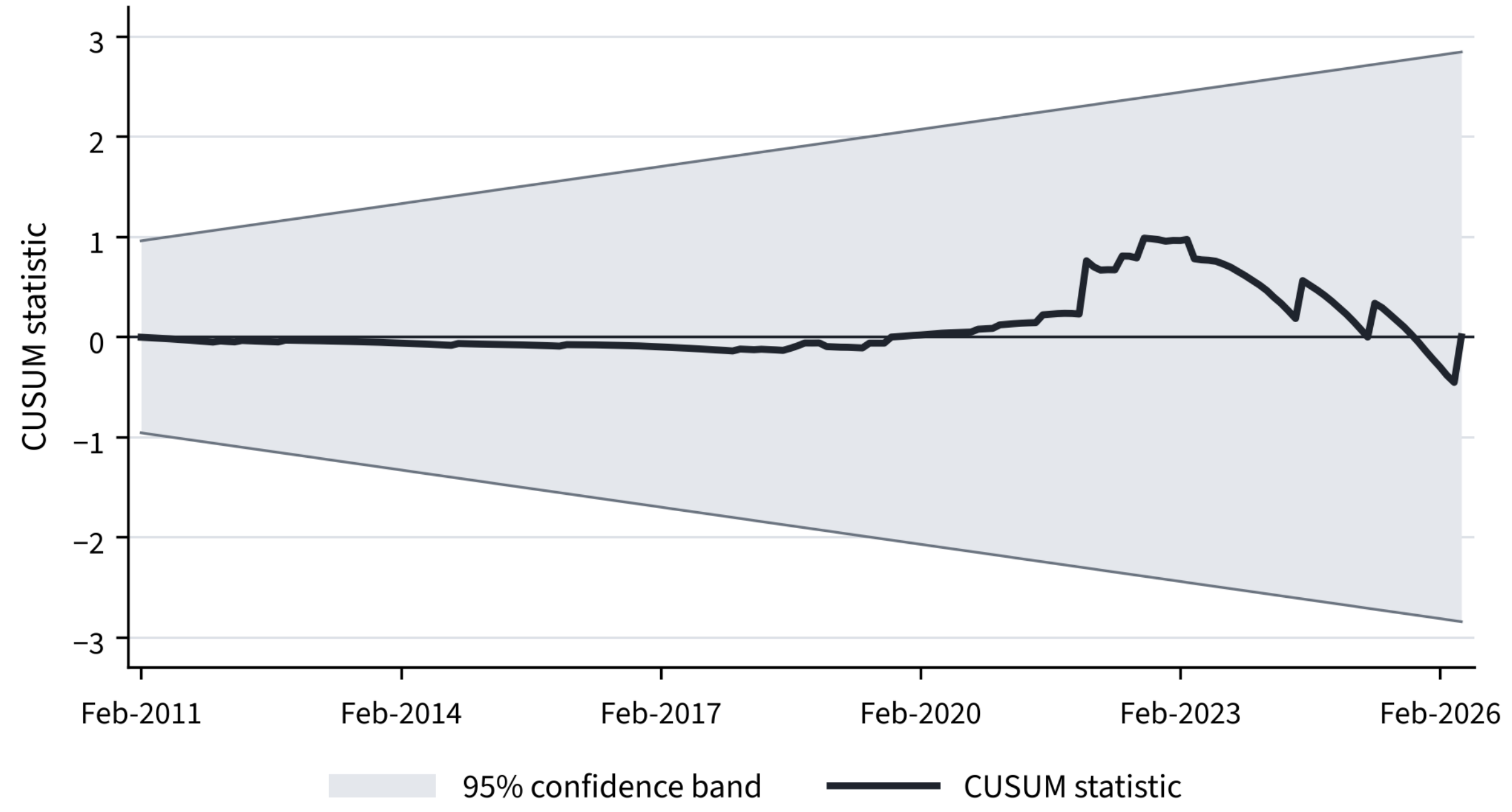

**Fig. 5.** Recursive CUSUM stability test for the rule-based tariff benchmark.

**Note:** The CUSUM statistic is plotted against the 95% confidence band. Remaining within the confidence band indicates that the null of parameter stability is not rejected at the 5% level.

**Table 6.** Robustness checks for the regulation-compliant ARDL model.

| Robustness check | Specification / sample | CPI coefficient / elasticity | MCP coefficient / elasticity | Result |
|---|---|---|---|---|
| Alternative lag structure | ARDL(2,1,0), no constant; 2011m3–2026m5 | 17.7280 <br> ($p = 0.000$) | 0.1674 <br> ($p = 0.031$) | Positive and significant |
| Log specification | Log-ARDL(1,1,0), with constant; 2011m2–2026m5 | 0.5939 <br> ($p = 0.000$) | 0.1828 <br> ($p = 0.029$) | Positive and significant |
| Pre-2018 subsample | ARDL(1,1,0), no constant; 2011m2–2017m12 | −4.7759 <br> ($p = 0.968$) | 1.5450 <br> ($p = 0.797$) | Not significant |
| Post-2018 subsample | ARDL(1,1,0), no constant; 2018m2–2026m5 | 16.1612 <br> ($p = 0.000$) | 0.1707 <br> ($p = 0.045$) | Positive and significant |
| Lagged-CPI specification | ARDL(1,0,0), no constant; 2011m2–2026m5 | 17.2476 <br> ($p = 0.000$) | 0.1615 <br> ($p = 0.021$) | Positive and significant |

**Notes:** The table reports long-run coefficients for level specifications and long-run elasticities for the log specification. The dependent variable is the monthly pre-tax electricity bill before subsidy, or its logarithm in the log model. The log model is used only as a robustness check and not to derive the regulation-compliant level rule. Pre-2018 coefficients are insignificant, whereas post-2018 and lagged-CPI estimates are positive, significant, and close to the full-sample benchmark, indicating stronger cost pass-through in the high-inflation, high-volatility regime.

The sub-period estimates clarify why the full-sample relationship is driven primarily by the later part of the sample. In the pre-2018 period, the long-run CPI and MCP coefficients are statistically indistinguishable from zero, with estimated coefficients of −4.7759 for CPI and 1.5450 for MCP. This weak relationship reflects the relatively stable administered tariff regime prevailing before the sharp inflationary and wholesale-price shocks of the later period, when regulated residential tariffs changed infrequently and cost pass-through was limited. By contrast, the post-2018 subsample produces positive and statistically significant long-run coefficients, with $\beta_{CPI} = 16.1612$ and $\beta_{MCP} = 0.1707$. These values are close to the full-sample regulation-compliant benchmark, $\beta_{CPI} = 17.3011$ and $\beta_{MCP} = 0.1623$, indicating that the full-sample rule is strongly informed by the post-2018 regime in which inflation and wholesale-price pressures became binding.

This comparison also has implications for regulatory calibration. For retrospective policy evaluation, the full-sample benchmark is preferable because it uses all available information and captures both the earlier low-pass-through regime and the later high-pass-through regime. For prospective operative calibration, however, the post-2018 estimates may be more informative because they reflect the more recent environment of high inflation, wholesale-price volatility, and stronger cost pass-through. Nevertheless, because the post-2018 sample is shorter and includes crisis-period observations, these estimates should be treated as calibration evidence rather than as a mechanical replacement for the full-sample benchmark.

As a further robustness check, we re-estimate the regulation-compliant model using a one-month lag of CPI instead of contemporaneous CPI. This lagged-CPI specification addresses the possibility that regulated tariffs respond to inflation with administrative delay rather than within the same month. The resulting ARDL(1,0,0) no-constant specification produces long-run coefficients of $\beta_{CPI}(t-1) = 17.2476$ and $\beta_{MCP} = 0.1615$, both statistically significant. These estimates are almost identical to the full-sample regulation-compliant benchmark, $\beta_{CPI} = 17.3011$ and $\beta_{MCP} = 0.1623$. The lagged-CPI robustness check therefore confirms that the main result is not driven by the timing convention used for CPI: whether inflation enters contemporaneously or with a one-month lag, the rule-based tariff benchmark remains anchored to inflation and wholesale market prices with very similar long-run coefficients.

The final robustness check examines rolling 60-month estimates of the long-run CPI coefficient. Fig. 6 illustrates the evolution of this coefficient over time, together with the full-sample benchmark and the zero line. The rolling estimates show that the CPI coefficient is not constant across the sample, indicating that the strength of inflation pass-through to regulated electricity bills varies across regulatory and macroeconomic regimes. This instability is consistent with the sub-period results reported in Table 6, where the relationship is weak before 2018 but becomes statistically meaningful in the post-2018 period. The rolling evidence therefore supports using the full-sample ARDL rule as a long-run benchmark while recognizing that operative calibration may give greater weight to the post-2018 regime.

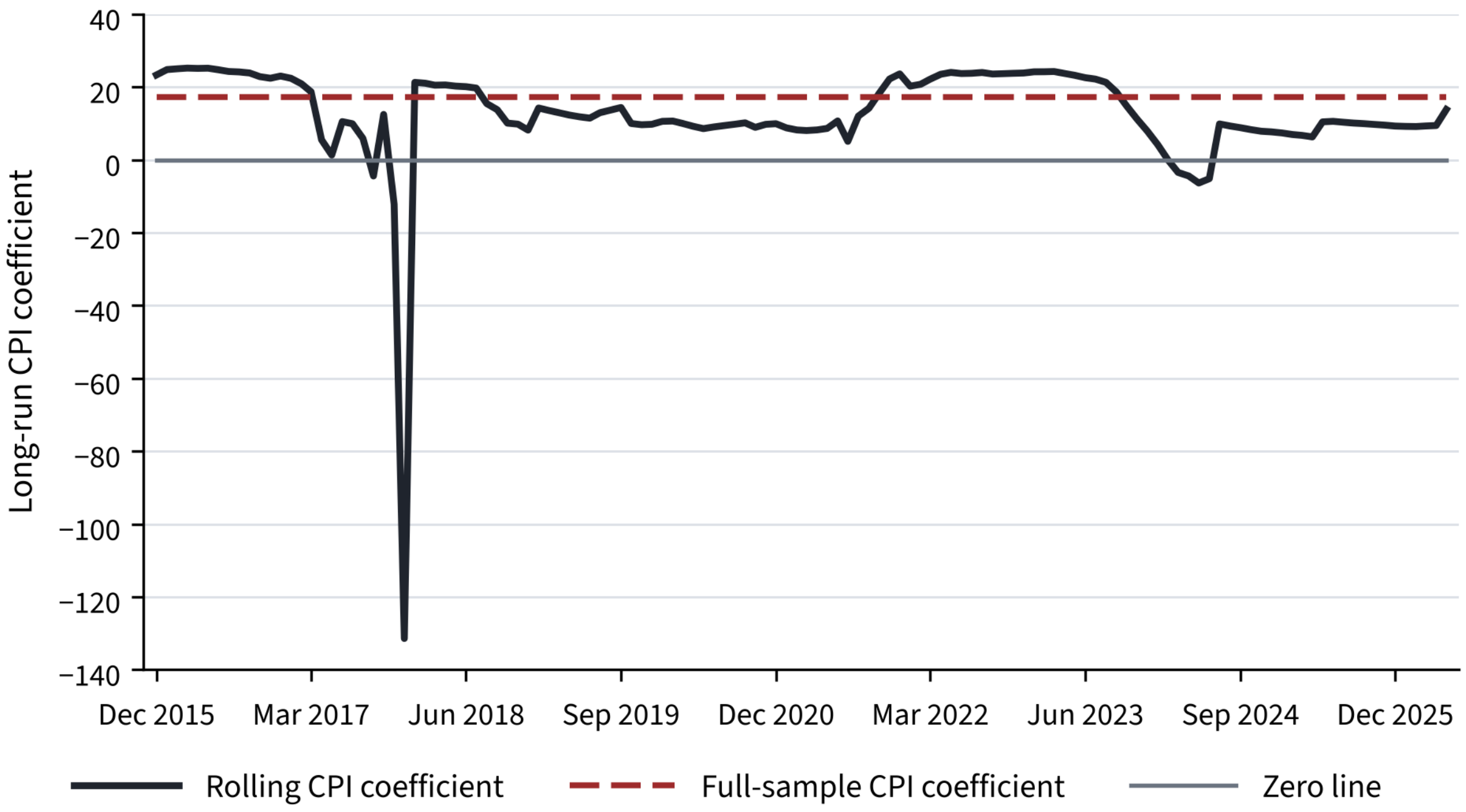

**Fig. 6.** Rolling 60-month long-run CPI coefficient.

**Note:** The rolling coefficient is estimated using 60-month windows. The dashed full-sample line corresponds to the long-run CPI coefficient from the regulation-compliant no-constant ARDL(1,1,0) benchmark.

# 6 Interpretation and implications of the results

The empirical findings presented in the preceding section suggest a persistent gap between observable cost drivers and realized regulated tariff outcomes, especially during periods of macroeconomic and wholesale-market stress. The estimated rule-based benchmark captures the broad long-run relationship between residential electricity bills, CPI, and MCP, while the residual diagnostics indicate that actual tariff adjustment is more complex than the parsimonious model can fully explain. These deviations are consistent with delayed adjustment, discretionary smoothing, and policy intervention, but they may also reflect omitted cost components, nonlinearities, or regime-dependent pass-through. The rule-based specification should therefore be interpreted primarily as a transparent benchmarking device rather than as a definitive attribution model for every deviation from cost-reflective pricing.

Against this background, the contrast between the current regulatory framework detailed in Table 7 and the rule-based alternative presented in Table 8 illustrates two different approaches to tariff governance. The existing framework relies on cost assessment, regulatory discretion, and ex post correction mechanisms, whereas the proposed rule-based framework links tariff adjustment to observable cost drivers and makes subsidy choices more explicit. These tables therefore do not merely present alternative bill calculations; they illustrate two different regulatory logics:

one based on administrative cost review and discretionary adjustment, and the other on transparent, automated benchmarking.

**Table 7.** Components of the current household electricity bill under the existing tariff regime.

| Item | Value | Unit | Formula / basis |
| --- | --- | --- | --- |
| Billing start date | 01.01.2026 | date | A |
| Billing end date | 31.01.2026 | date | B |
| Total electricity consumption | 300.00 | kWh | C |
| Number of billing days | 30 | days | $D = B - A$ |
| Daily baseline consumption threshold | 8 | kWh | E |
| Energy unit price, Tier 1 | 0.4941 | TL/kWh | F |
| Energy unit price, Tier 2 | 1.6155 | TL/kWh | G |
| Network use-of-system charge | 1.8362 | TL/kWh | H |
| Retail supply service charge | Not separately disclosed | – | Included in aggregated charges |
| Distribution service charge | Not separately disclosed | – | Included in aggregated charges |
| Transmission service charge | Not separately disclosed | – | Included in aggregated charges |
| Technical losses charge | Not separately disclosed | – | Included in aggregated charges |
| Non-technical losses charge | Not separately disclosed | – | Included in aggregated charges |
| All-in unit charge, Tier 1 | 2.3302 | TL/kWh | $I = F + H$ |
| All-in unit charge, Tier 2 | 3.4516 | TL/kWh | $J = G + H$ |
| Electricity consumption, Tier 1 | 240.00 | kWh | $K = D \times E$ |
| Electricity consumption, Tier 2 | 60.00 | kWh | $L = C - K$ |
| Electricity charge, Tier 1 | 559.26 | TL | $M = I \times K$ |
| Electricity charge, Tier 2 | 207.10 | TL | $N = J \times L$ |
| Electricity charge before taxes | 766.35 | TL | $O = M + N$ |
| Electricity and gas consumption tax rate | 5.00 | % | P |
| Electricity and gas consumption tax | 10.78 | TL | $Q = [(F \times K) + (G \times L)] \times P / 100$ |
| Value-added tax rate | 10.00 | % | R |
| Value-added tax | 77.71 | TL | $S = (O + Q) \times R / 100$ |
| Total indirect taxes | 88.49 | TL | $T = Q + S$ |
| Electricity bill payable after subsidy | 854.84 | TL | $U = O + T$ |
| Effective tax burden | 10.35 | % | $V = 100 \times T / U$ |

| Item | Value | Unit | Formula / basis |
|---|---|---|---|
| Electricity bill before subsidy | 1739.70 | TL | $W$ |
| Electricity subsidy | 884.86 | TL | $Y = W - U$ |
| Subsidy rate | 50.86 | % | $Z = 100 \times Y / W$ |

**Notes:** The table reports the current-bill decomposition for a representative residential consumer using 300 kWh over 30 days in January 2026. “Not separately disclosed” indicates cost components that are included within aggregated tariff items rather than shown as distinct line items. The before-subsidy bill is the stated invoice baseline used for subsidy calculation. Amounts are rounded to two decimal places at the line-item level.

**Table 8.** Components of the proposed rule-based household electricity bill, January 2026.

| Item | Value | Unit | Formula / basis |
|---|---|---|---|
| Billing month | January 2026 | month | $A$ |
| Total electricity consumption | 300.00 | kWh | $B$ |
| Number of billing days | 30 | days | $C$ |
| Consumer price index | 115.73 | index, 2025 = 100 | $D$ |
| Weighted average market clearing price | 2929.40 | TL/MWh | $E$ |
| CPI coefficient | 17.301122 | coefficient | $F$ |
| MCP coefficient | 0.1623129 | coefficient | $G$ |
| Electricity bill before subsidy, excluding taxes | 2477.74 | TL | $H = (D \times F) + (E \times G)$ |
| All-in unit charge | 8.2591 | TL/kWh | $I = H / B$ |
| Retail supply service charge | 0.1486 | TL/kWh | $K$ |
| Distribution service charge | 1.0552 | TL/kWh | $L$ |
| Transmission service charge | 0.0988 | TL/kWh | $M$ |
| Technical loss rate | 2.05 | % | $AA$ |
| Non-technical loss rate | 8.59 | % | $BB$ |
| Energy unit price | 6.2875 | TL/kWh | $O = (I - K - L - M) / [1 + (AA / 100) + (BB / 100)]$ |
| Technical losses unit cost | 0.1289 | TL/kWh | $N = O \times AA / 100$ |
| Regulated non-energy unit charge, excluding non-technical losses | 1.4315 | TL/kWh | $J = K + L + M + N$ |
| Unit non-technical losses cost | 0.5401 | TL/kWh | $X = O \times BB / 100$ |
| Electricity and gas consumption tax rate | 5.00 | % | $P$ |
| Electricity and gas consumption tax | 94.31 | TL | $Q = (B \times O) \times P / 100$ |

| Item | Value | Unit | Formula / basis |
| --- | --- | --- | --- |
| Value-added tax rate | 10.00 | % | $R$ |
| Value-added tax | 257.21 | TL | $S = (H + Q) \times R / 100$ |
| Total indirect taxes | 351.52 | TL | $T = Q + S$ |
| Electricity bill before subsidy, including taxes | 2829.26 | TL | $U = H + T$ |
| Non-technical losses cost | 162.03 | TL | $Y = X \times B$ |
| Electricity bill payable after subsidy | 854.84 | TL | $Z$ |
| Electricity subsidy, excluding non-technical losses | 1812.39 | TL | $W = U - Y - Z$ |
| Subsidy rate, excluding non-technical losses | 64.06 | % | $V = 100 \times W / U$ |

**Notes:** The rule-based bill before subsidy is calculated using the estimated long-run coefficients from the regulation-compliant ARDL model and January 2026 values of CPI and MCP. The technical and non-technical loss rates are set at 2.05% and 8.59%, respectively (EMRA, 2025a). The final payable bill is held fixed at 854.84 TL for comparability, so the table isolates tariff formation, subsidy transparency, and the explicit treatment of non-technical losses rather than imposing an immediate change in the representative consumer’s payable bill. Calculations use unrounded intermediate values; displayed amounts are rounded to two decimal places for TL totals and four decimal places for unit charges.

Table 7 details the components of a household’s electricity bill under the current cost-based regime. At first glance, the bill appears comprehensive, segmenting consumption into tiered tariffs and listing various tax obligations. However, the apparent precision masks profound structural deficiencies inherent to cost-plus regulation. The most critical shortcoming is the information asymmetry between the regulator and the regulated companies. In this system, the regulator relies heavily on data provided by the utilities to determine operational expenditures and capital allowances. Because the regulator cannot perfectly verify the necessity or efficiency of every investment, companies are incentivized to engage in “gold-plating”—overstating costs or over-investing in capital assets to inflate their guaranteed returns. Under the current structure shown in Table 7, these inflated costs are bundled into opaque categories such as the “Network Use-of-System Charge” (Line H). This single line-item aggregates distinct activities—such as transmission, distribution, meter reading, and theft recovery—making it virtually impossible for consumers or independent analysts to scrutinize the efficiency of any specific service.

This opacity is not accidental but rather a relatively recent regression in regulatory transparency. Until the end of 2015, the EMRA explicitly detailed “Network Use-of-System (NUoS)” components within its tariff tables, allowing for public scrutiny of distinct cost items. However, following significant public backlash regarding the “Technical and Non-Technical Losses Charge”—specifically the costs associated with electricity theft—the regulator ceased disclosing these specific components at the beginning of 2016. Consequently, the current bill structure effectively socializes the cost of illegal usage among paying customers without a transparent accounting of the financial burden. Furthermore, the billing format presents a distorted view of state support. While Table 7 highlights an “electricity subsidy” (Line Z), the figure presented as the “electricity bill before subsidy” (Line W) is calculated based on the LRST/SKTT rather than reflecting the actual cost of service. This creates a misleading baseline for the subsidy calculation. The true economic cost is further obscured by the operations of the state-owned Electricity Generation Corporation (EUAS), which procures electricity from the spot market but sells it, along with its own generation, to private Assigned Supply Companies at a significantly discounted wholesale rate. This negative price spread creates a substantial financial deficit, resulting in a massive public loss that does not appear on the invoice but is ultimately borne by the taxpayer.

Table 8 presents the components of the proposed rule-based electricity bill for the same consumption profile. The comparison is intentionally calibrated so that the final electricity bill payable after subsidy matches the current-system payable amount shown in Table 7. It should therefore be interpreted as an institutional transparency comparison, not as evidence that the rule-based framework would mechanically reduce or stabilize the consumer’s payable bill in this illustrative case. The main difference lies in how the bill is derived and displayed. The proposed methodology uses the long-run coefficients from the parsimonious regulation-compliant ARDL model, $\beta_{CPI} = 17.3011$ and $\beta_{MCP} = 0.1623$, to anchor the representative monthly pre-tax bill to the Consumer Price Index and the Market Clearing Price. These variables serve as transparent cost-driver proxies, including the pass-through effects that are otherwise embedded in wholesale prices and broader inflationary dynamics. The comparison also makes explicit that maintaining the same payable amount under a higher rule-based benchmark requires a larger transparent subsidy component. This is not presented as a cost-saving result, but as a governance improvement: the subsidy burden becomes visible, budgetable, and separable from the tariff-formation rule itself. The primary contribution is therefore methodological and institutional rather than numerical. The proposed rule provides a transparent benchmark for market reform while preserving price-signal information that is obscured under politically constrained tariff suppression and opaque cross-subsidization.

The structural incentives for the transmission and distribution sectors are also radically realigned in the proposed framework. Under the current regime, there is no correlation between the revenues of distribution and transmission companies and the volume of electricity they handle; consequently, these entities lack the motivation to increase throughput or expand capacity efficiently. The proposed system, by linking revenue to the unit service charge and the actual volume of electricity distributed, introduces strong incentives for operational efficiency. To support this market structure, Table 8 explicitly unbundles the “Non-Technical Losses Cost” as a separate line item. By isolating the cost of theft and proposing its financing through central government budget transfers rather than cross-subsidies from honest consumers, the rule-based system ensures that the financial burden of theft is visible. When this cost appears explicitly on the national budget, the government has a direct fiscal incentive to enforce the rule of law and support measures to reduce illegal usage. Furthermore, the enactment of this proposal would legally codify the government’s commitment to these fiscal transfers. This shift also restores equity to the market: currently, the financial burden of theft falls disproportionately on honest consumers who pay their bills. By transferring this cost to the general budget, the burden is shared by all citizens, correcting the injustice of penalizing compliant ratepayers for the failure of theft prevention.

Furthermore, the transition to a rule-based system necessitates a comprehensive restructuring of subsidy mechanisms and retail competition. Technically, the sum of the “Network Use-of-System Charge” (NUoS) and the “Non-Technical Losses Cost” in the proposed framework (Table 8) has been calibrated to equal the aggregated NUoS charge in the current system (Table 7), while the individual components—including retail supply, distribution, transmission, and technical losses—are estimates derived from sources published by the regulatory authority. In the proposed system, the “retail supply service charge” in Table 8 will be determined within a perfectly competitive market where private supply companies operate freely across all distribution regions. This reform is critical because, currently, subsidies are applied exclusively to Assigned Supply Companies (GTS), rendering it impossible for private supply companies to compete with incumbents whose sales prices are subsidized by over 50%; as a result, private suppliers have been effectively wiped out of the market. In the recommended approach, designated incumbent suppliers will serve only those consumers who have not selected a private provider, with prices capped according to the methodology specified in Table 8. Critically, the “subsidy rate” (Line V) must be applied neutrally, determined solely by the consumer’s income level regardless of the specific service provider. Unlike the current opaque system, these subsidies must be strictly income-focused and funded directly from the public budget allocated for social transfers. This structure grants the government a powerful and transparent policy lever: the “subsidy rate” (Line V). Should the rule-based tariff yield a final price deemed socially unsustainable due to external shocks, the government can intervene by adjusting this explicit subsidy rate rather than manipulating the underlying tariff formula. This ensures that political interventions are conducted openly through social policy channels, leaving the market price signals intact. This structural separation ensures that the energy market functions as a venue for efficient exchange rather than a concealed vehicle for social policy. Furthermore, for the retail segment, this rule establishes a clear “Price-to-Beat.” By setting the regulated tariff through a transparent formula, competitive suppliers gain a stable benchmark against which they can innovate and offer discounts, thereby unlocking the retail competition that has been stifled by the uncertainty of the current administrative pricing.

Implementing this rule-based pricing mechanism requires a precise redefinition of the regulator’s role, particularly given the natural monopoly characteristics of the electricity sector. The feasibility of such a rule-based pricing mechanism in the Turkish context is not merely theoretical; it has precedent. As discussed in recent literature on Turkish energy reforms (Erdogdu, 2025), similar automatic pricing mechanisms have been successfully implemented in the national oil and LPG markets. In these sectors, end-user prices are indexed to international product prices and exchange rates, removing the regulator from daily price-setting decisions. This transition significantly curbed the informal economy and ensured that domestic pump prices moved in tandem with global realities, thereby depoliticizing the sector. The success of the automatic pricing rule in the motor fuel market serves as a robust proof-of-concept for the electricity sector. It demonstrates that when the regulator steps back from micro-management and relies on transparent, rule-based oversight, market efficiency improves, and the shadow economy recedes.

While rule-based pricing is conceptually similar to mechanisms successfully implemented in the motor fuel market, a fundamental distinction exists: electricity distribution and transmission are natural monopolies where no alternative service provider exists if a regional operator fails. Therefore, the regulator cannot merely observe; it must actively structure the market to simulate competitive pressures. Table 9 outlines the critical duties of the regulator under this proposed architecture.

As outlined in Table 9, the regulator’s primary mandate shifts from micro-managing cost components to enforcing the rule-based tariff architecture and allocating formula-based revenues transparently among market participants. The reference to twenty-one distribution companies and fifteen TEIAS operational regions reflects the current institutional separation between the privatized regional distribution structure and the operational organization of the state-owned transmission network; the proposed framework does not require these numbers to be identical. Importantly, unbundling and privatization of transmission are not absolute prerequisites for implementing rule-based end-user tariff regulation, because the formula itself determines the total pre-tax charge payable by end users. However, they are highly recommended as complementary reforms for efficient market design. Separating transmission into clearly accountable operational entities and, where institutionally feasible, introducing privatization, benchmarking, or auction-based allocation of network-service rights would strengthen cost discipline, improve performance incentives, and reduce the scope for opaque cross-subsidization. In this architecture, the regulator may determine how the formula-based tariff revenue is distributed among generation, transmission, distribution, retail supply, loss compensation, and other sectoral functions, but it should not add further non-tax charges on top of the amount generated by the rule. To safeguard security of supply, the regulator should also maintain clear continuity-of-service and mandatory asset-transfer rules for cases in which a network operator fails or exits the market.

**Table 9.** Proposed redefinition of regulatory functions and market architecture.

| No. | Regulatory function | Current implementation | Rule-based implementation |
| --- | --- | --- | --- |
| 1 | Scope of application | Tariff decisions are implemented within the country-specific legal and institutional framework of the Turkish electricity market. | The methodology is generic and can be recalibrated for different jurisdictions, consumer groups, and market structures. Turkiye serves as the empirical application. |
| 2 | Licensing | Licensing is conducted as a standard administrative procedure to verify minimum technical, legal, and financial requirements. | Licensing remains a core regulatory function, with continued verification of technical competence, financial capacity, and compliance capability. |
| 3 | Rule-making | The regulator determines price caps, operational expenditures, investment allowances, and correction factors through periodic administrative review. | The regulator defines the tariff-setting methodology, admissible variables, update calendar, review intervals, and exceptional-intervention rules ex ante. |
| 4 | Tariff parameter setting | Tariff parameters are partly determined through cost submissions, regulatory audits, and discretionary approval of company-specific cost items. | Tariff parameters are estimated using transparent and replicable methods based on publicly observable data, subject to periodic recalibration rather than ad hoc revision. |
| 5 | Wholesale energy-cost signal | Wholesale energy costs enter the tariff indirectly through regulated procurement arrangements, public supply contracts, and administrative tariff decisions. | MCP or an equivalent wholesale price index serves as the transparent energy-price anchor, while other system-cost components are treated separately. |
| 6 | End-user tariff scope and cost recovery | Energy, network, retail service, renewable-support, tax, and loss-related components may be bundled within aggregated tariff categories, making it difficult to distinguish the regulated electricity charge from taxes, subsidies, and internal cost-allocation items. | The rule determines the total pre-tax regulated end-user electricity charge. Generation, transmission, distribution, retail service, renewable-support, technical-loss, and other sectoral cost categories are recovered within the formula-based amount and allocated among market participants through separate regulatory settlement, benchmarking, auction, or revenue-distribution mechanisms. No additional non-tax charges are added on top of the formula-based tariff; taxes are applied separately. |

| No. | Regulatory function | Current implementation | Rule-based implementation |
|---|---|---|---|
| 7 | Transmission | Transmission is treated as a national regulated monopoly activity under TEIAS, with costs recovered through regulated transmission tariffs. | Transmission costs are recovered from within the formula-based pre-tax end-user tariff through transparent regulatory settlement or revenue-allocation mechanisms. Transmission unbundling and privatization are not absolute prerequisites for rule-based tariff regulation, but they are highly recommended as complementary reforms for efficient market design, stronger cost discipline, and improved operational accountability. |
| 8 | Distribution | Distribution is organized through 21 regional distribution companies with approved revenue requirements, investment allowances, and target loss ratios. | Distribution-company revenues are recovered from within the formula-based pre-tax end-user tariff through transparent regulatory allocation mechanisms. Benchmarking, performance targets, periodic review, and auction-based mechanisms should be used where institutionally feasible to strengthen efficiency incentives. |
| 9 | Retail supply service | Retail service costs are incorporated into regulated supply tariffs and may not be fully visible as a separate consumer-facing component. | Retail supply service costs are recovered from within the formula-based pre-tax end-user tariff. Where feasible, these costs should be separately identified for regulatory settlement and exposed to competitive pressure, benchmarking, or benchmark-based regulation. |
| 10 | Technical losses | Technical losses are included in regulated network cost calculations and recovered through tariff components. | Technical losses are treated as an engineering-based network cost and recovered from within the formula-based pre-tax end-user tariff. Their internal allocation is governed by transparent loss benchmarks, efficiency targets, and regulatory settlement mechanisms. |

| No. | Regulatory function | Current implementation | Rule-based implementation |
| --- | --- | --- | --- |
| 11 | Non-technical losses | Non-technical losses are partly socialized through tariff structures, with limited visibility for consumers and taxpayers. | Non-technical losses are explicitly separated from ordinary network-cost recovery and treated as an enforcement and fiscal-policy issue. They are identified within the rule-based tariff architecture but should not be automatically socialized among paying consumers through hidden cross-subsidies. Where public support is required, it should be financed transparently through the public budget or explicit policy instruments rather than added as an opaque charge on top of the formula-based end-user bill. |
| 12 | Subsidies and affordability policy | Affordability objectives are pursued through tariff suppression, implicit public-sector transfers, and partially visible invoice subsidies. | Subsidies are separated from tariff formation and applied transparently after the formula-based pre-tax end-user tariff is determined. Affordability support should be financed through the public budget or explicitly defined social-policy instruments, rather than by altering the tariff formula or adding hidden cross-subsidies to the end-user bill. |
| 13 | Service quality | Service-quality indicators are monitored through regulatory reporting, but their link to tariff outcomes and consumer-facing transparency remains limited. | Service-quality standards are defined through measurable indicators, including continuity of supply, outage duration, voltage quality, connection performance, and complaint resolution, with explicit performance incentives or penalties. |
| 14 | Monitoring and audit | Regulatory oversight relies heavily on company-reported cost data, ex post corrections, and administrative verification. | Monitoring focuses on data integrity, compliance with the rule, service-quality performance, loss reduction, and verification of separately regulated cost components. |
| 15 | Enforcement | Enforcement may be weakened by delayed corrections, political constraints, or negotiated adjustment paths. | Enforcement is rule-based, with pre-specified sanctions for non-compliance, delayed reporting, manipulation of data, failure to meet service standards, or breach of loss-reduction obligations. |

Finally, the success of this system relies on the assumption of “full information,” a prerequisite for perfect competition. As indicated in Table 9, the regulator is tasked with closely monitoring market indicators and systematically disseminating this data to the public. This transparency empowers consumers and investors, allowing the price signals embedded in the rule-based framework to function effectively.

In summary, the transition from the cost-based system detailed in Table 7 to the rule-based framework in Table 8 represents a shift from discretionary cost review toward transparent benchmark-based tariff adjustment. Because the illustrative comparison holds the final payable bill constant, its main implication is not short-run consumer-bill reduction but improved visibility of the tariff base, subsidy requirement, and treatment of non-technical losses. The proposed approach reduces the scope for information asymmetry by relying on observable cost drivers and by separating tariff formation from subsidy policy. It also provides a clearer framework for regulatory accountability: the regulator sets and monitors the rule, while any affordability intervention is made explicit through the subsidy component rather than hidden within the tariff itself. In this sense, the rule-based framework offers a more transparent and replicable architecture for electricity tariff governance under inflation, wholesale-price volatility, and institutional constraints.

# 7 Conclusion

This study develops and evaluates a transparent, rule-based approach to electricity tariff setting that replaces discretionary, audit-centered pricing with an automatic benchmark anchored to observable economic fundamentals. While the empirical illustration focuses on residential consumers, this choice is motivated by data transparency and analytical clarity rather than conceptual limitation. The underlying logic of the proposed framework is general and applies equally to commercial, industrial, and other consumer categories, with appropriate normalization for consumption profiles and tariff structures. Using Turkiye as a demanding case study, the analysis supports a parsimonious long-run benchmark linking regulated electricity bills to consumer price inflation and wholesale market clearing prices. The ARDL results indicate that these variables explain the main movements in the constructed tariff benchmark, while the exchange rate does not enter independently once wholesale-price and inflation channels are accounted for. The estimated error-correction dynamics imply gradual adjustment toward the rule-based benchmark, and the implied rule tracks observed tariff outcomes reasonably well except during periods when actual tariffs deviate materially from the benchmark, consistent with delayed adjustment, discretionary smoothing, or other unmodelled policy factors.

The significance of these findings lies in demonstrating the feasibility of “regulation by rule” as a practical alternative to discretionary cost-plus approaches across electricity consumer segments. The paper does not claim that the specific coefficients estimated here constitute an optimal or final tariff formula. Rather, their primary role is illustrative: they show that it is empirically possible to derive stable, economically interpretable parameters linking tariffs to fundamental cost drivers using publicly observable data. In a real-world regulatory application, such parameters would need to be estimated using richer datasets, disaggregated cost information, longer samples, and additional explanatory variables tailored to the characteristics of each consumer group. The central contribution is therefore methodological and institutional, not numerical. By translating econometric evidence directly into a transparent pricing rule, the framework constrains regulatory discretion *ex ante*, improves predictability, and restores price signals that are essential for efficient consumption, investment, and market entry decisions.

The practical implications extend beyond household pricing. For commercial and industrial users, where electricity costs directly affect competitiveness and investment, predictable and rule-based tariff adjustment can reduce regulatory risk and limit abrupt price corrections. More generally, the approach offers regulators a replicable benchmark against which actual tariff paths can be evaluated, deviations can be identified, and the fiscal and distributional consequences of policy interventions can be made explicit. By separating tariff formation from subsidy design, the framework also clarifies the respective roles of market regulation and social policy, allowing governments to pursue affordability objectives transparently without distorting underlying cost signals.

Several limitations merit acknowledgment. First, the empirical implementation relies on aggregate monthly data and a representative consumption level, abstracting from heterogeneity across users, voltage levels, and time-of-use patterns. Second, the estimated parameters inevitably reflect historical regulatory behavior, including periods of suppressed pass-through, which may influence short-run dynamics even when long-run relationships are stable. The weak pre-2018 relationship should therefore be interpreted in this context: during the earlier, relatively stable administered-price regime, tariff adjustments were infrequent and cost pressures were less binding, whereas the post-2018 period provides more informative variation for identifying inflation and wholesale-price pass-through. Third, institutional features specific to Turkiye—such as the treatment of non-technical losses and public generation pricing—may affect the quantitative calibration of the rule elsewhere, even if the underlying logic remains valid.

These limitations point to clear directions for future research. Extending the framework to multiple consumer classes using disaggregated tariff and cost data would allow explicit analysis of distributional and competitiveness effects. Cross-country applications could assess the robustness of rule-based pricing under different inflation regimes, fuel mixes, and governance structures. Methodological extensions incorporating regime shifts, stochastic volatility, or explicit welfare analysis would further strengthen the policy relevance of the approach. Most importantly, future work can move from illustrative parameterization toward regulatory-grade estimation based on comprehensive datasets and formally embedded within tariff-setting processes.

In closing, the paper shows that credible electricity tariff reform does not hinge on identifying a single “correct” set of parameters, but on committing to a transparent, enforceable, and empirically grounded rule. By demonstrating that such a rule can be derived, tested, and replicated—even under high inflation, price volatility, and institutional constraints—the study highlights the broader importance of rule-based governance as a foundation for efficiency, credibility, and long-term sustainability in electricity markets.

## Declarations

**Author note.** At the time of writing this article, Erkan Erdogdu has been working as Head of Group at the Turkish energy market regulator (Energy Market Regulatory Authority) for more than 20 years. The author received his doctorate degree from Cambridge University and was given the title of “Associate Professor” in the field of economics by the Turkish Interuniversity Council. The opinions, findings, and conclusions presented herein are solely those of the author, and should be regarded as the product of his own intellectual journey; they do not reflect, nor claim to represent, the views of any institution with which he is affiliated.

**CRediT authorship contribution statement. Erkan Erdogdu:** Writing – review & editing, Writing – original draft, Visualization, Validation, Software, Resources, Project administration, Methodology, Investigation, Formal analysis, Data curation, Conceptualization.

**Declaration of generative AI and AI-assisted Technologies in the Writing Process.** The author declares that no generative AI tools or AI-assisted technologies were employed in the research, drafting, writing, or editing of this manuscript. All content was generated through the independent work of the author, and responsibility for the originality, accuracy, and integrity of the manuscript remains solely with the author.

**Declaration of Competing interest.** The author has no relevant financial or non-financial interests or personal relationships that could have appeared to influence the work reported in this paper to disclose. This research did not receive any specific grant from funding agencies in the public, commercial, or not-for-profit sectors.

**Acknowledgements.** I am deeply grateful to the Editor and the two anonymous Reviewers for the time, care, and intellectual generosity they devoted to this paper. Their thoughtful and constructive comments not only helped sharpen the empirical analysis and clarify the policy argument, but also encouraged a more balanced and careful interpretation of the evidence. A paper rarely reaches its final form along a straight path; it is shaped through questions, doubts, revisions, and the perspectives of those willing to read it closely. In that sense, the review process left a meaningful imprint on this work and substantially strengthened the manuscript. I therefore owe a sincere debt of gratitude to the Editor and Reviewers for helping the paper become a clearer, more rigorous, and more measured version of what it initially set out to be. Any remaining errors, omissions, or shortcomings are, of course, solely my own.

**Data availability.** This study involves the analysis of datasets, with all relevant data provided as supplementary material.

# References

Akkemik, K.A., Oğuz, F., 2011. Regulation, efficiency and equilibrium: a general equilibrium analysis of liberalization in the Turkish electricity market. Energy 36, 3282–3292.

Antmann, P., 2009. Reducing Technical and Non-Technical Losses in the Power Sector. World Bank, Washington, DC.

Apergis, N., Payne, J.E., 2011. Renewable and non-renewable electricity consumption–growth nexus: evidence from emerging market economies. Appl. Energy 88, 5226–5230.

Averch, H., Johnson, L.L., 1962. Behavior of the firm under regulatory constraint. Am. Econ. Rev. 52, 1052–1069.

Bagdadioglu, N., Odyakmaz, N., 2009. Turkish electricity reform. Util. Policy 17, 144–152.

Borenstein, S., 2005. The long-run Efficiency of real-time electricity pricing. Energy J. 26, 93–116.

Campbell, A., 2018. Cap prices or cap revenues? The dilemma of electric utility networks. Energy Econ. 74, 802–812.

Catik, N., 2020. A time-varying VAR investigation of the relationship among electricity, fossil fuel prices and exchange rate in Turkey. J. Econ. Forecast. 23, 60–77.

CBRT, 2025. USD Dollar Exchange Rates - Banknotes, Exchange Rates – Banknotes (Daily). Central Bank of the Republic of Türkiye, Ankara, Türkiye.

Coady, D., El-Said, M., Gillingham, R., Kpodar, K., Medas, P., Newhouse, D., 2006. The Magnitude and Distribution of Fuel Subsidies: Evidence from Bolivia, Ghana, Jordan, Mali, and Sri Lanka. International Monetary Fund, Washington, DC.

Depuru, S.S.S.R., Wang, L., Devabhaktuni, V., 2011. Smart meters for power grid: challenges, issues, advantages and status. Renew. Sust. Energ. Rev. 15, 2736–2742.

Di Bella, G., Grigoli, F., 2017. Power it up: strengthening the electricity sector to improve efficiency and support economic activity. Energy Econ. 67, 375–386.

Durakoğlu, S.M., 2011. Political institutions of electricity regulation: the case of Turkey. Energy Policy 39, 5578–5587.

EMRA, 2025a. Electricity Market Annual Sector Report 2024.

EMRA, 2025b. Electricity Tariff Tables Used as a Basis for Electricity Bills, Electricity Tariff Tables. Energy Market Regulatory Authority (EMRA), Ankara, Türkiye.

Erdogdu, E., 2007. Regulatory reform in Turkish energy industry: an analysis. Energy Policy 35, 984–993.

Erdogdu, E., 2014. The political economy of electricity market liberalization: a cross-country approach. Energy J. 35, 91–128.

Erdogdu, E., 2025. Economic policy reform in energy markets: balancing market efficiency with institutional realities. J. Econ. Policy Reform. 28, 1–24.

EXIST, 2025. Market Clearing Price (MCP), Day-Ahead Market (DAM) Market Clearing Prices. Energy Exchange Istanbul (EXIST/EPİAŞ), Istanbul, Türkiye.

Foster, V., Witte, S.H., 2020. Falling Short: A Global Survey of Electricity Tariff Design. World Bank, Washington, DC.

Freier, J., von Loessl, V., 2022. Dynamic electricity tariffs: designing reasonable pricing schemes for private households. Energy Econ. 112, 106146.

Guo, B., Weeks, M., 2022. Dynamic tariffs, demand response, and regulation in retail electricity markets. Energy Econ. 106, 105774.

Jamasb, T., Pollitt, M., 2000. Benchmarking and regulation: international electricity experience. Util. Policy 9, 107–130.

Jamasb, T., Pollitt, M., 2005. Electricity market reform in the European Union: review of progress toward liberalization & integration. Energy J. 26, 11–41.

Jamil, F., Ahmad, E., 2019. Policy considerations for limiting electricity theft in the developing countries. Energy Policy 129, 452–458.

Jamison, M.A., 2014. Regulation: price cap and revenue cap. In: Capehart, B.L. (Ed.), Encyclopedia of Energy Engineering and Technology. CRC Press / Taylor & Francis, New York, pp. 1518–1524.

Joskow, P.L., 2008. Lessons learned from electricity market liberalization. Energy J. 29, 9–42.

Khinsamone, S., Zhang, Y., Khamphengvong, V., Chanthasombath, S., 2025. Cointegration between electricity prices and the consumer price index in Lao PDR. Bull. Appl. Econ. 12, 1–13.

Kojima, M., 2016. Fossil Fuel Subsidy and Pricing Policies: Recent Developing Country Experience. World Bank, Washington, DC.

Komives, K., Foster, V., Halpern, J., Wodon, Q., 2005. Water, Electricity, and the Poor: Who Benefits from Utility Subsidies? The World Bank, Washington, DC.

Kuosmanen, T., 2012. Stochastic semi-nonparametric frontier estimation of electricity distribution networks: application of the StoNED method in the Finnish regulatory model. Energy Econ. 34, 2189–2199.

Laffont, J.-J., Tirole, J., 1986. Using cost observation to regulate firms. J. Polit. Econ. 94, 614–641.

Leibenstein, H., 1966. Allocative efficiency vs. “X-efficiency”. Am. Econ. Rev. 56, 392–415.

Littlechild, S.C., 1983. Regulation of British Telecommunications’ Profitability: Report to the Secretary of State. Department of Industry, London.

MENR, 2024. 275 Billion Lira State Support for Bills (Faturalara 275 Milyar Liralık Devlet Desteği). Republic of Türkiye Ministry of Energy and Natural Resources.

Mirza, F.M., Bergland, O., 2012. Pass-through of wholesale price to the end user retail price in the Norwegian electricity market. Energy Econ. 34, 2003–2012.

Narayan, P.K., Smyth, R., 2008. Energy consumption and real GDP in G7 countries: new evidence from panel cointegration with structural breaks. Energy Econ. 30, 2331–2341.

Pesaran, M.H., Shin, Y., Smith, R.J., 2001. Bounds testing approaches to the analysis of level relationships. J. Appl. Econ. 16, 289–326.

Posner, R.A., 1975. The social costs of monopoly and regulation. J. Polit. Econ. 83, 807–827.

Pradhan, A.K., Rout, S., Khan, I.A., 2021. Does market concentration affect wholesale electricity prices? An analysis of the Indian electricity sector in the COVID-19 pandemic context. Util. Policy 73, 101305.

Smith, T.B., 2004. Electricity theft: a comparative analysis. Energy Policy 32, 2067–2076.

Tasdoven, H., Fiedler, B.A., Garayev, V., 2012. Improving electricity efficiency in Turkey by addressing illegal electricity consumption: a governance approach. Energy Policy 43, 226–234.

TurkStat, 2026. Consumer price index numbers (2025=100), Consumer Price Index, June 2026. Turkish Statistical Institute (TurkStat), Ankara, Türkiye.

Vernon, R., 1971. Sovereignty at Bay: The Multinational Spread of U.S. Enterprises. Longman.

## Appendix A. Supplementary data

Supplementary data to this article can be found online at https://doi.org/10.1016/j.eneco.2026.109551.